\documentclass[a4paper,fleqn]{cas-dc}
\def\tsc#1{\csdef{#1}{\textsc{\lowercase{#1}}\xspace}}
\tsc{WGM}
\tsc{QE}

\usepackage{graphicx} 
\usepackage{float}
\usepackage[numbers]{natbib}
\usepackage{bm}
\usepackage{placeins}
\usepackage{soul}
\usepackage{xcolor}
\usepackage{dsfont}
\usepackage{enumitem}

\usepackage{amsmath,amsfonts}
\usepackage{algorithmic}
\usepackage{algorithm}
\usepackage{array}
\usepackage[caption=false,font=normalsize,labelfont=sf,textfont=sf]{subfig}
\usepackage{textcomp}
\usepackage{stfloats}
\usepackage{url}
\usepackage{verbatim}
\usepackage{graphicx}
\usepackage{balance}
\usepackage{xurl}
\DeclareMathOperator*{\argmin}{arg\,min}

\usepackage{subfig}
\usepackage{lastpage}
\usepackage{flushend}
\usepackage{amsmath,amsfonts}
\usepackage{cleveref}

\newtheorem{remark}{Remark}
\newcolumntype{P}[1]{>{\centering\arraybackslash}p{#1}}

\usepackage{enumitem}

\usepackage{balance}
\usepackage[normalem]{ulem} 
\usepackage{xparse,soul} 
\soulregister\cite7 
\soulregister\citep7 
\soulregister\citet7 
\soulregister\ref7 
\soulregister\pageref7 
\usepackage{xcolor}
\usepackage{lineno}
\usepackage[normalem]{ulem}
\usepackage{dsfont}

\ExplSyntaxOn
\cs_gset:Npn \__first_footerline:
{
    \group_begin:
    \small
    \sffamily
    \__short_authors: :~
    { \rmfamily \itshape Preprint }
    \group_end:
}
\ExplSyntaxOff

\begin{document}
\let\WriteBookmarks\relax
\def\floatpagepagefraction{1}
\def\textpagefraction{.001}

\title [mode = title]{Surrogate-Assisted Nested Hardware-Control Co-Design towards High-Acceleration and High-Bandwidth Precision Motion Systems}


\author[1]{Jingjie Wu}[style=chinese]
\ead{jingjie.wu@wisc.edu}
\credit{Methodology, Validation, Software, Data curation, Writing - Original draft preparation}

\author[1]{Lei Zhou}[style=chinese]
\ead{lei.zhou@wisc.edu}
\credit{Writing – review & editing, Supervision, Methodology, Funding acquisition, Conceptualization.}

\makeatletter
\def\printorcid{}
\makeatother

\makeatletter
\ExplSyntaxOn
\ExplSyntaxOff
\makeatother

\affiliation[1]{organization={Department of Mechanical Engineering, University of Wisconsin-Madison},
    addressline={1513 University Avenue}, 
    city={Madison},
    postcode={53706 WI}, 
    country={USA}}

\begin{abstract}
Photolithography and wafer inspection are critical to integrated circuit manufacturing, and their throughput depends on the acceleration and control performance of the wafer and reticle stages. To meet rising productivity demands, next-generation precision motion systems must achieve high control precision and bandwidth while reducing stage mass for higher acceleration. However, lightweight stages typically have lower structural resonance frequencies, which limit bandwidth and strongly couple the hardware and control designs. To address this challenge, this paper presents a surrogate-assisted, multi-objective, nested hardware-control co-design (CCD) framework for precision motion stages. The framework uses multiphysical finite element (FE) modeling to capture the continuum structural dynamics of the moving stage and optimizes the hardware design, sensor placement, and controller to maximize closed-loop bandwidth with guaranteed robustness, while surrogate models reduce the number of computationally expensive FE simulations. The framework is first validated on a cantilever beam case study, where it approximates the reference Pareto front with 90\% fewer function evaluations than a grid search, and the experimentally measured bandwidth of the selected design (152~Hz) closely matches the prediction (154~Hz). It is then applied to an over-actuated magnetically levitated precision stage prototype, where the co-designed stages outperform a sequentially designed baseline, improving acceleration by up to 12\% and control bandwidth by up to 16\%. The roles of over-actuation, additional sensors, and servo stiffness through active control of flexible modes are also evaluated. These results demonstrate the effectiveness and computational efficiency of the proposed framework for co-designing high-acceleration, high-bandwidth precision motion systems. 
\end{abstract}



\shorttitle{Surrogate-Assisted Nested Hardware-Control Co-Design towards High-Acceleration High-Bandwidth Precision Motion Systems}
\shortauthors{Wu et~al.}

\tnotetext[1]{This work is supported by the U.S. National Science Foundation via award \#2440781.}
   
\maketitle

\section{Introduction}









Advancing high-precision motion systems increasingly requires pushing both acceleration and control bandwidth, two metrics fundamental to throughput and precision across a wide range of high-tech applications. 
For example, in photolithography machines and wafer/reticle inspection tools for integrated circuit (IC) manufacturing and metrology, the acceleration capability and servo performance of the wafer and reticle stages directly determine machine throughput and accuracy \cite{oomen2018advanced, song2024motion}. Similarly, in laser-based machine tools, the speed and control performance of the galvanometer scanners determine productivity and machining quality \cite{yoo2016high}. In these high-performance mechatronic systems, however, acceleration and control bandwidth often encounter a trade-off. With the actuator's force limited by thermal constraints, lightweight designs are essential for higher acceleration. Yet reducing weight typically also reduces the stiffness of the moving stage or rotor, which lowers the resonance frequencies of its flexible dynamics and thereby limits the achievable control bandwidth \cite{wu2025transcending}. This fundamental trade-off calls for multi-objective design optimization methods that can fully exploit the attainable performance.

Another effect that the weight reduction causes is that it incurs coupling between the hardware and control system design in these mechatronic systems. Today's mechatronic system design typically take a sequential design process: hardware is designed first with its dynamic performance in mind, and the controller is synthesized afterward~\cite{oomen2013connecting}. However, as stage structures become lighter while keeping the same size, their resonance frequencies fall near or even within the target control bandwidth, tightly coupling the hardware and control designs. As a result, sequential design approaches can become overly conservative and limit the attainable system performance. Unlocking superior performance therefore requires a design optimization framework that accounts for the system's multiphysical nature and explicitly addresses this hardware-control coupling. 

One promising tool to address this challenge is the hardware-control co-optimization, also known as control co-design (CCD), in which the hardware design parameters and the control policy are optimized within a unified framework~\cite{garcia2019control}. Since the early 2000s, CCD has attracted significant attention and has been applied successfully in a variety of domains such as wind turbine \cite{deshmukh2016multidisciplinary}, automotive ~\cite{ge2021dynamic}, and thermal-fluid system \cite{nash2019combined},  as summarized in a recent review~\cite{da2024engineering}. Despite these advances, several key challenges remain in applying CCD to the design of high-bandwidth, high-acceleration precision motion systems: 
\begin{enumerate}[leftmargin=*]\setlength\itemsep{0pt}
    \item Most prior CCD studies rely on analytical lumped-parameter plant models to keep the problem tractable~\cite{allison2014co, nash2021robust, lhachemi2015structured}. Precision motion stages, however, have complex geometries and continuum spatial-temporal dynamics that require computationally intensive finite element (FE) simulations, so established CCD formulations cannot be applied directly. Recent studies \cite{wang2019integrated, wu2022control} have applied CCD to precision positioning systems with FE-simulated plant dynamics, but they rely on finite-difference gradients or heuristic algorithms, which scale poorly as the number of hardware design parameters grows. Topology-optimization-based CCD~\cite{van2017integrating, delissen2023integrated} avoids this issue but has so far been limited to two-dimensional designs.

    \item These prior CCD studies of precision motion systems also typically optimize a single objective formed as a weighted sum of performance indices \cite{da2024engineering}, which limits the designer's ability to explore trade-offs and identify the best achievable performance.

    \item The number and placement of actuators and sensors are critical design decisions. Over-actuation and over-sensing, in which additional actuators and sensors are used to regulate the stage dynamics, have shown great potential for improving performance by exploiting symmetry and introducing servo stiffness~\cite{laro2010lightweight, van2014exploiting}. However, to the best of our knowledge, the number and placement of actuators and sensors have not been systematically incorporated into CCD of systems with continuum dynamics. 
\end{enumerate}  
    

To address these gaps, this work proposes a multi-objective closed-loop CCD framework tailored to systems with complicated geometry and exhibiting continuum dynamics, providing an effective and computationally efficient design tool for high-performance precision motion systems. 
The framework uses a nested CCD formulation~\cite{herber2019nested, sundarrajan2021towards} defined for every combination of the number of controlled channels and the number of actuators and sensors. For each combination, an outer loop optimizes the hardware parameters, while an inner loop optimizes the actuator/sensor placement and synthesizes a controller that maximizes the closed-loop bandwidth subject to robustness constraints. A surrogate-assisted multi-objective optimization approach is adopted in the outer loop to reduce the number of computationally expensive FE evaluations. 
The framework is first evaluated and experimentally validated on a cantilever beam case study, and then applied to a lightweight over-actuated magnetically levitated stage, referred to as \textit{FleXstage} \cite{wu2025transcending}, under three actuation/sensing scenarios to demonstrate its performance gains and computational efficiency. 
The contributions of this paper are as follows:
\begin{itemize}[leftmargin=*]\setlength\itemsep{0pt}

    
    \item A hardware-control co-design formulation for high performance precision motion systems that explicitly accounts for the plant's continuum spatial-temporal dynamics and the number and placement of actuators and sensors, and that optimizes for control bandwidth. This holistic formulation enables synergistic performance improvements beyond the limits of existing techniques. 

    \item A surrogate-assisted nested solution strategy that identifies the Pareto front between acceleration and control bandwidth using a small number of expensive FE evaluations.

    \item Evaluation of the methodology on a cantilever beam case study, with experiments validating both the accuracy of the FE-based model and the closed-loop bandwidth predicted by the co-design. 
    
    \item Design optimization of a magnetically levitated precision motion stage, yielding Pareto-optimal designs that outperform a sequentially designed baseline and quantifying the benefits of over-actuation and over-sensing.


\end{itemize}


The rest of this article is organized as follows. 
Section~\ref{sec:problem_statement} presents the problem statement. Section~\ref{sec:CCD_Formulation} presents the proposed surrogate-assisted nested multi-objective CCD framework for over-actuated precision motion systems with continuum dynamics. Section~\ref{sec:cantilever} evaluates the framework on a cantilever beam case study and validates it experimentally. Section~\ref{sec:simulation_results} presents and discusses the optimization results for a magnetically levitated precision stage. Finally, Section~\ref{sec:conclusion} concludes the paper and outlines future work.

\section{Problem Statement}  \label{sec:problem_statement}

\subsection{Dynamic Model and Problem Statement} \label{sec:case_study_modeling}

 The dynamics of a precision motion system, considering both the rigid-body motion and the flexible dynamics within the frequency range being considered, can generally be described as  
\begin{align} \label{eqn:mech_EOM_1}
\begin{split}
M(\theta_p)\ddot{x}+D(\theta_p)\dot{x}+K(\theta_p)x &= F(\theta_p,\theta_a)u,
\\
    y &= H(\theta_p,\theta_s)x.
\end{split}
\vspace{-2mm}
\end{align} 
Here, $x\in \mathbb{R}^m$ contains the rigid-body and flexible-mode displacements in modal coordinates, $u \in \mathbb{R}^{n_u}$ is the vector of control inputs, and $y\in \mathbb{R}^{n_y}$ is the vector of sensor measurements, where $m$, $n_u$, and $n_y$ are the numbers of modeled modes, actuation inputs, and sensors, respectively. $M$, $D$, and $K$ are the diagonal modal mass, damping, and stiffness matrices; $F$ is the input matrix that maps the control inputs to the modal coordinates; and $H$ is the output matrix that maps the modal coordinates to the measurements. 
The vector $\theta_p$ contains the geometric design parameters that govern the stage's structural dynamics, and $\theta_a$ and $\theta_s$ contain the actuator and sensor locations that determine the input and output matrices, respectively. 
For a stage exhibiting continuum structural dynamics, the system matrices in \eqref{eqn:mech_EOM_1} are obtained from FE simulation followed by model order reduction for each given set of $\theta_p$, $\theta_a$, and $\theta_s$. 

\begin{figure}
\centering
\subfloat{
\includegraphics[trim={0mm 0mm 0mm 0mm},clip,width =1\columnwidth, keepaspectratio=true]{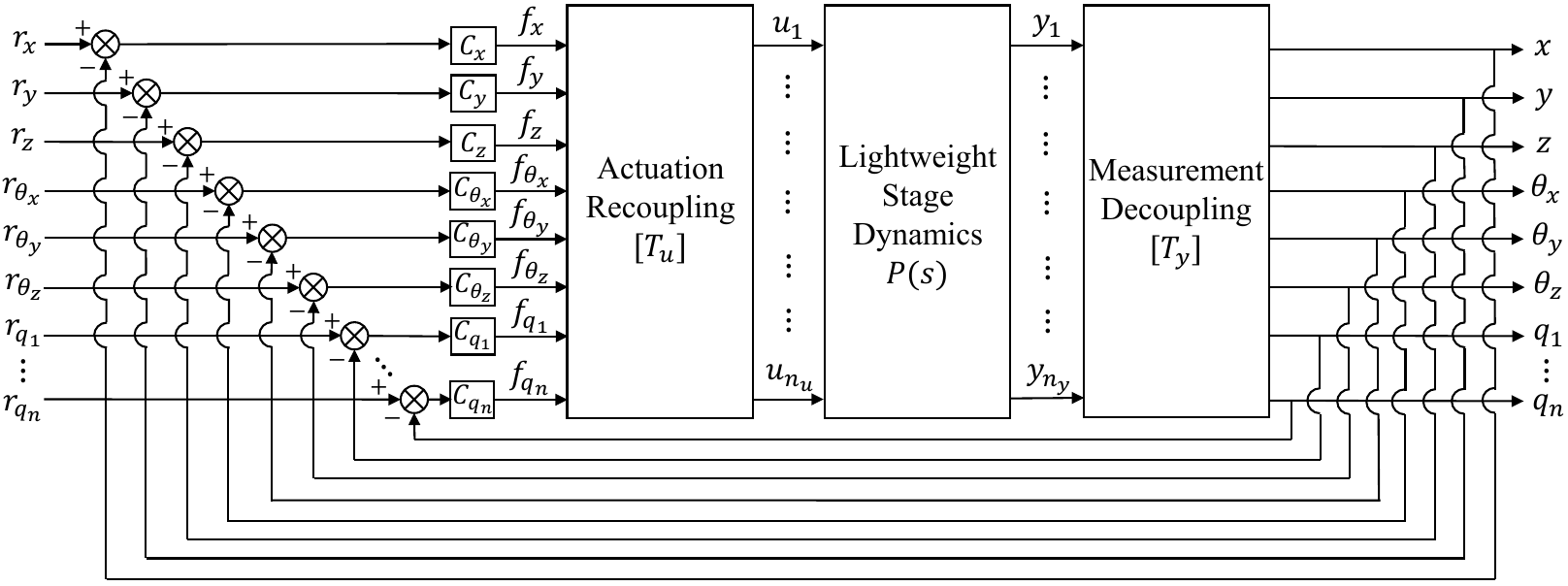}}
\vspace{-2mm}
\caption{Control block diagram of the decoupled lightweight motion stage. $T_u\in \mathbb{R}^{n_u \times (6+n)}$ is the force decoupling matrix and $T_y\in \mathbb{R}^{(6+n) \times n_y}$ is the measurement decoupling matrix.}
\vspace{-6mm}
\label{fig:control_diagram}
\end{figure}

Based on the dynamic model \eqref{eqn:mech_EOM_1}, feedback controllers can then be designed. Fig.~\ref{fig:control_diagram} shows a general control block diagram in which the six rigid-body degrees of freedom (DOFs) and the first $n$ flexible modes of a lightweight motion stage are decoupled into single-input, single-output (SISO) channels and controlled independently. Here, $n\geq0$ is the number of actively controlled flexible modes: $n= 0$ corresponds to conventional precision motion control, where only the rigid-body axes are actively controlled, while $n=1$ corresponds to a stage whose first flexible mode is deliberately compliant and actively controlled to introduce servo stiffness and/or servo damping \cite{wu2025transcending}. 
The plant model $\mathcal{P}(s):u\to y$ is obtained from \eqref{eqn:mech_EOM_1} with an assumed modal damping ratio. 
The control inputs and measurements are then decoupled via the transformations $u = T_u f$ and $g=T_y y$, where $f=[f_x,f_y,f_z,f_{\theta_x},f_{\theta_y},f_{\theta_z},f_{q_1},\dots,f_{q_n}]^{\top}$ contains the decoupled modal actuation inputs and $g=[x,y,z,\theta_x,\theta_y,\theta_z,q_1,\dots,q_n]^{\top}$ contains the decoupled modal displacements.
The resulting $(6+n)\times(6+n)$ decoupled plant $\mathcal{G}(s):f \to g$ is
{\setlength{\mathindent}{5pt}
\begin{align} \label{eqn:G_decp}
\hspace{-5pt}
    \mathcal{G}(s): \begin{bmatrix}  \dot{x} \\ \ddot{x} \\ g \end{bmatrix} = 
    \begin{bmatrix}
        0  & I & 0 \\
        -M^{-1} K  & -M^{-1} D & M^{-1} \tilde{F} \\
        \tilde{H} & 0 & 0
    \end{bmatrix} 
    \begin{bmatrix}
        x\\ \dot{x} \\ f
    \end{bmatrix},
\end{align}
}
where $\tilde{F} = FT_u$ and $\tilde{H}=T_yH$. A common choice of decoupling matrices is $T_u=F_{sub}^{\dagger}$ and $T_y= H_{sub}^{\dagger}$, where $\dagger$ denotes the Moore-Penrose pseudoinverse, and $F_{sub}\in \mathbb{R}^{(6+n)\times n_u}$ and $H_{sub}\in \mathbb{R}^{n_y\times (6+n)}$ consist of the first $6+n$ rows of $F$ and the first $6+n$ columns of $H$, respectively. The decoupled plant is diagonally dominant at low frequencies, which permits a decentralized controller $\mathcal{C}(s) \in \mathbb{C}^{(6+n)\times(6+n)}$ with nonzero entries only on its diagonal, as illustrated in Fig.~\ref{fig:control_diagram}. 
The $(6+n)$ SISO feedback controllers can then be synthesized to meet the required dynamic performance.

The hardware-control co-design problem for the precision motion system can thus be stated as follows: subject to hardware design constraints and closed-loop robustness requirements, optimize the hardware parameters (the geometric parameters $\theta_p$ and electromagnetic parameters $\theta_{em}$), the numbers of actuators and sensors ($n_u$ and $n_y$), their locations ($\theta_a$ and $\theta_s$), and the controller parameters $\theta_c$ to obtain the Pareto front that captures the trade-off between competing design objectives, such as acceleration capability and closed-loop control bandwidth.

\subsection{Discussion of CCD Challenges}

The problem outlined above is a multi-objective CCD problem with multiphysical system dynamics. Simultaneous CCD formulations, in which a single optimization program includes both plant and controller parameters as decision variables, have been successful in many engineering domains, but they are not well suited to precision motion stages for the following reasons:

\begin{itemize}[leftmargin=*]\setlength\itemsep{0pt}
    
    \item \textbf{Computational cost:} Precision stages have complex geometries and continuum structural dynamics, so modeling their plant dynamics requires high-fidelity 3D FE simulations. The resulting computational cost makes population-based algorithms that evaluate the FE model directly impractical.
    
    \item \textbf{Unavailable gradients:} The bandwidth objective and robustness constraints have no analytical relationship with the hardware parameters, so gradient-based solvers cannot be applied directly. Approximating the gradients by finite differences would require multiple FE evaluations per iteration, making the problem computationally intractable.
    
    \item \textbf{Nonsmoothness and nonconvexity:} The control bandwidth and robustness metrics are nonsmooth, nonconvex functions of a large number of decision variables, increasing the risk of convergence to poor local optima. 
    
    \item \textbf{Heterogeneous variables:} The decision variables include continuous hardware and controller parameters with widely different scales and ranges, together with the discrete numbers of actuators and sensors, $n_u$ and $n_y$, which are difficult to optimize simultaneously in a single program. 
\end{itemize}

This work addresses these challenges by developing a practical and computationally efficient method for the design and control of high-performance, lightweight precision positioning stages. 
\section{Surrogate-Assisted Nested Hardware-Control Co-Design}   \label{sec:CCD_Formulation}

\begin{figure}
\centering
\subfloat{
\includegraphics[trim={0mm 0mm 0mm 0mm},clip,width =1\columnwidth, keepaspectratio=true]{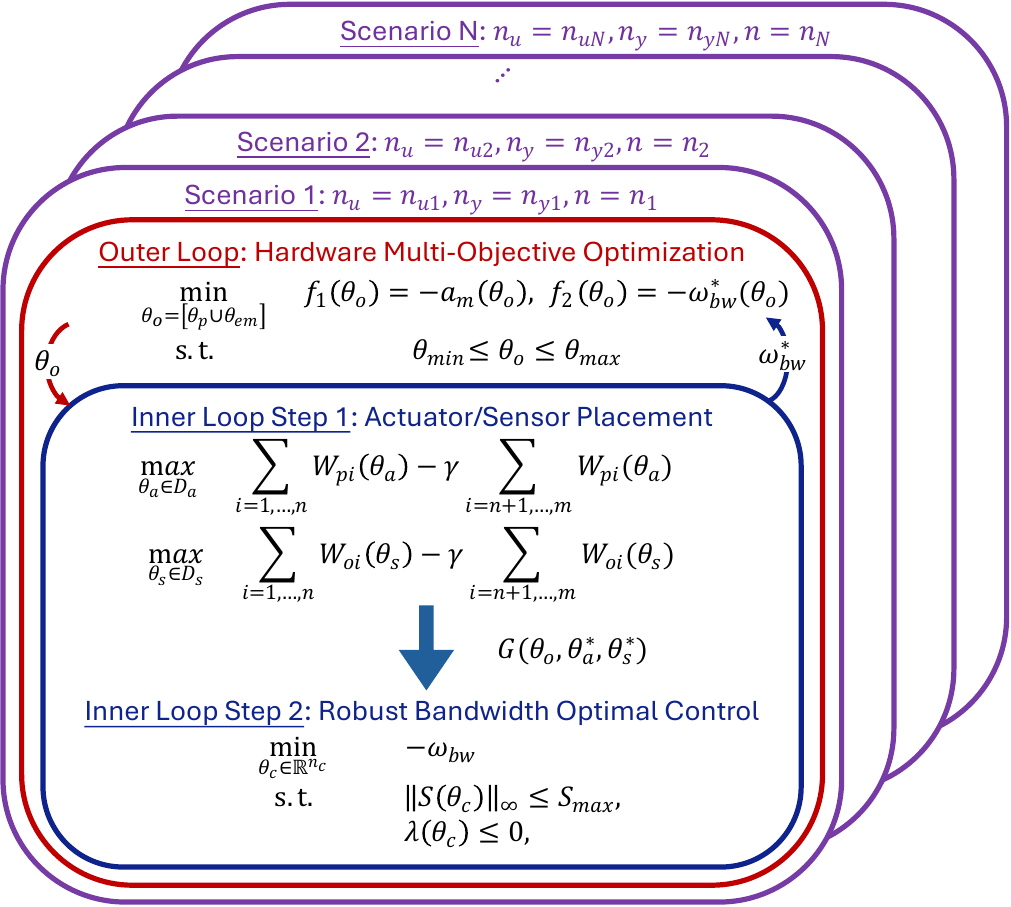}}
\vspace{-2mm}
\caption{Diagram for surrogate-assisted nested multi-objective control co-design framework. 
}
\vspace{-2mm}
\label{fig:nested_diagram}
\end{figure}

To address the challenges of solving the multi-objective CCD problem for precision motion systems, this work proposes the three-layer nested CCD formulation shown in Fig.~\ref{fig:nested_diagram}. The outermost layer enumerates all combinations of the number of actuators $n_u$, the number of sensors $n_y$, and the number of actively controlled flexible modes $n$, thereby handling these discrete variables explicitly. 
For each combination, or scenario, a nested CCD problem is formulated: the outer loop solves the multi-objective hardware design optimization problem, while the inner loop sequentially solves an actuator/sensor placement optimization problem and a robust bandwidth optimal control problem.

Compared with simultaneous CCD, in which hardware and controller parameters are optimized in a single program, the nested formulation in Fig.~\ref{fig:nested_diagram} separates the control-related variables from the hardware design variables, significantly reducing the dimensionality and complexity of the outer-loop optimization. It also allows a tailored optimal control techniques to be used in the inner loop, further reducing the computational burden. As a result, the approach improves computational efficiency and convergence while still capturing the coupling between plant and controller design.

After all actuator/sensor combinations have been evaluated, the Pareto fronts obtained from the individual nested CCD problems are merged, and the final design can be selected from this unified set of Pareto-optimal solutions. Assuming that each inner-loop optimization converges to its global optimum, the resulting Pareto front is theoretically equivalent to that of a simultaneous CCD formulation, which ensures the overall optimality of the framework. A formal proof is given in the Appendix. 
The algorithms used in the inner and outer loops are introduced next. 

\begin{figure*}[t!]
\centering
\subfloat{
\includegraphics[trim={0mm 0mm 0mm 0mm},clip,width =1.6\columnwidth, keepaspectratio=true]{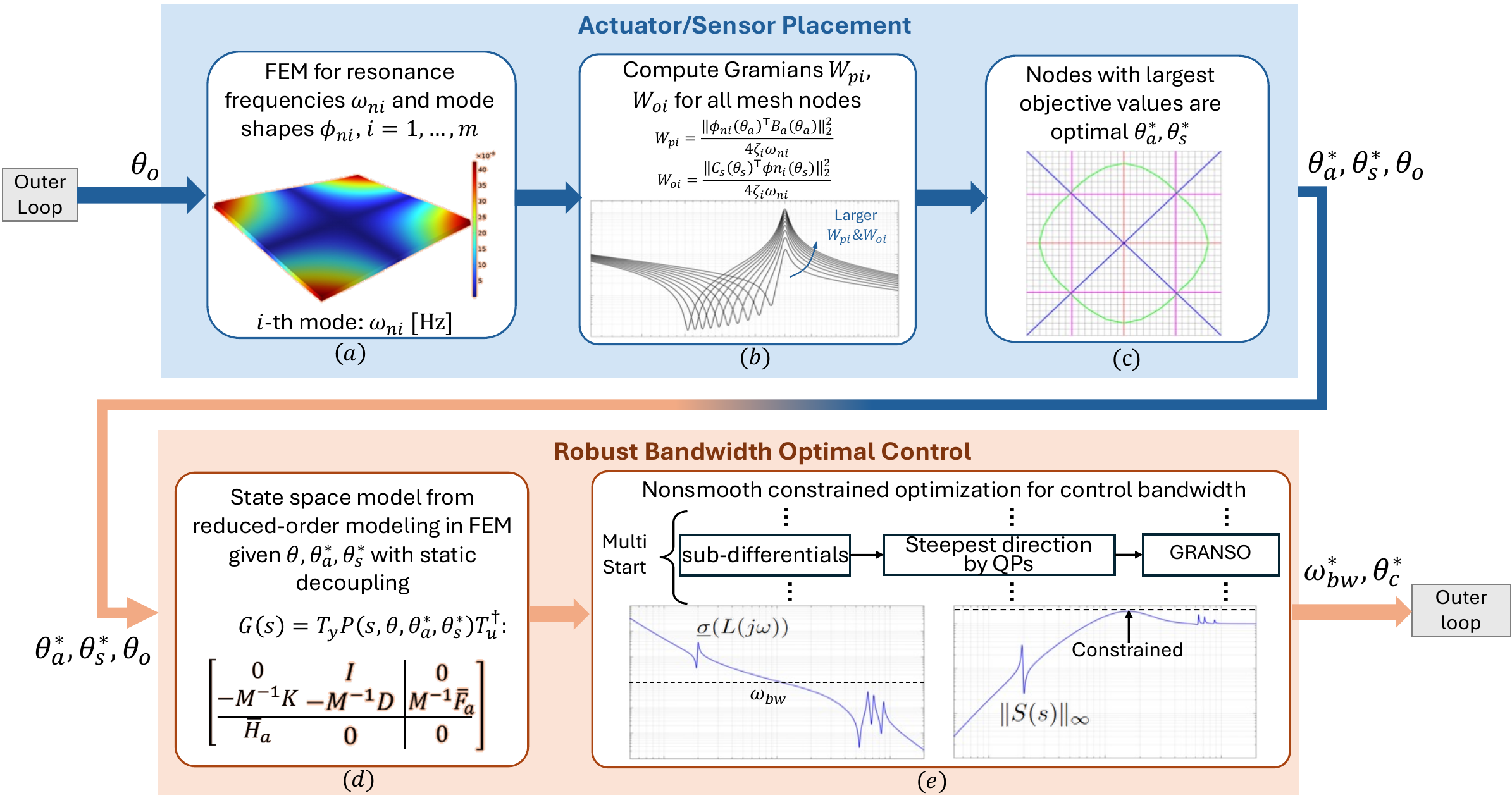}}
\vspace{-2mm}
\caption{Flowchart diagram illustrating the inner loop algorithm on actuator/sensor placement optimization (blue) and robust bandwidth optimal control (orange).} 
\vspace{-6mm}
\label{fig:inner_loop_flowchart}
\end{figure*} 

\subsection{Inner Loop Algorithm}   \label{sec:inner_algorithm}
The inner loop of the proposed nested CCD computes the maximum achievable control bandwidth $\omega_{bw}^*(\theta_o)$ for a given hardware configuration $\theta_o$. Its decision variables are the actuator and sensor location parameters, $\theta_a$ and $\theta_s$, and the controller design parameters $\theta_c$. 

As shown in the flowchart in Fig.~\ref{fig:inner_loop_flowchart}, the inner loop consists of two sequential steps: the first solves an optimal actuator/sensor placement problem, and the second solves a robust bandwidth optimal control problem. 
The algorithms for both steps are detailed below.







\subsubsection{Actuator and Sensor Placement}  \label{sec:inner_placement}
The first step of the inner loop takes the hardware parameters $\theta_o$ from the outer loop and determines the optimal actuator and sensor placement. For a given number of actively controlled flexible modes $n$, the placement problem is formulated as 
\begin{align}  \label{eqn:act_opt}
\medmuskip=0mu
\thinmuskip=0mu
\thickmuskip=0mu
&\max_{\theta_a\in{D_a}} ~~~ \sum_{i=1,...,n}W_{pi}(\theta_a) - \gamma\sum_{i=n+1,...,m} W_{pi}(\theta_a),\\  \label{eqn:sen_opt}
&\max_{\theta_s\in{D_s}} ~~~ \sum_{i=1,...,n}W_{oi}(\theta_s) - \gamma\sum_{i=n+1,...,m}W_{oi}(\theta_s),
\end{align}
where $D_a$ and $D_s$ denote the feasible placement domains for actuator and sensor locations, respectively; $\gamma>0$ is a user-defined weighting factor; and $W_{pi}$ and $W_{oi}$ are the controllability and observability Gramians of the $i$-th flexible mode~\cite{georges1995use}. These Gramians are computed as
\begin{small}
    \begin{align}  \label{eqn:gramians_comp}
    W_{pi} = \frac{\| \phi_i(\theta_a)^\top B_a(\theta_a)\|_2^2}{4\zeta_i\omega_{ni}},  \;
    W_{oi} = \frac{\| C_s(\theta_s)^\top \phi_i(\theta_s)\|_2^2}{4\zeta_i\omega_{ni}},
\end{align} 
\end{small}
where $\phi_i$ is the mass-normalized mode shape of the $i$-th flexible mode, 
$\omega_{ni}$ is its natural frequency, $\zeta_i$ is the assumed modal damping ratio, and $B_a$ and $C_s$ are the force and measurement assembly matrices with $n_u$ and $n_y$ columns, respectively, whose rows correspond to the FE degrees of freedom of $\phi_i$. 

Fig.~\ref{fig:inner_loop_flowchart} illustrates the procedure for solving \eqref{eqn:act_opt} and \eqref{eqn:sen_opt}. In each iteration, a structural FE simulation is performed for the hardware parameters $\theta_o$ to compute the resonance frequencies $\omega_{ni}$ and mode shapes $\phi_i$ of the flexible modes $i=1,\dots,m$ (Fig.~\ref{fig:inner_loop_flowchart}a). With a modal damping ratio $\zeta_i$ assumed for all modes, the controllability and observability Gramians of all flexible modes can then be computed for any actuator/sensor configuration. The Gramians $W_{pi}$ and $W_{oi}$ quantify how controllable and observable the corresponding flexible mode is for a given configuration: as illustrated in Fig.~\ref{fig:inner_loop_flowchart}b, larger values for a given mode lead to a higher resonance peak and a deeper anti-resonance in the frequency response, which imposes stricter limits on the achievable control bandwidth. To find the optimal placement, the objectives in \eqref{eqn:act_opt} and \eqref{eqn:sen_opt} are evaluated with the actuator or sensor placed at every mesh node within the placement domains $D_a$ and $D_s$, and the node with the highest objective value is selected as the optimal location (Fig.~\ref{fig:inner_loop_flowchart}c). In this way, the controllability and observability of the first $n$ flexible modes are maximized to reduce the controller gains required for active control of these modes, while those of the remaining modes are minimized to mitigate their impact on the control system.
For $n=0$, where only the rigid-body modes are actively controlled, the placement problem reduces to placing the actuators and sensors near the nodal lines of the flexible modes, minimizing the contribution of these modes to the plant dynamics (Fig.~\ref{fig:inner_loop_flowchart}c). 

It is also worthwhile to point out that this treatment is suitable when the positioning of the actuator/sensor location does not impact the electromagnetic and structural dynamics of the plant. When $\theta_a$ and $\theta_s$ are having overlaps with the hardware design parameters $\theta_0$, their optimization should be considered in the outer loop. More details of such treatment are discussed in the evaluations in Section~\ref{sec:cantilever} and \ref{sec:simulation_results}.



\subsubsection{Robust Bandwidth Optimal Control} \label{sec:inner_control}
With the hardware design parameter  $\theta_o$ from the outer loop and the actuator and sensor placements $\theta_{a}^*,\theta_{s}^*$ being determined from the first step, the plant dynamics for the motion system can be obtained by performing a reduced-order modeling (ROM) based on a FE simulation that captures the first  $m$ flexible modes. The resulting state space model $P(s,\theta_o,\theta_a^*,\theta_s^*):u\rightarrow y$ can be derived in the form of \eqref{eqn:mech_EOM_1}, as shown in Fig.~\ref{fig:inner_loop_flowchart}d. 
To enable decentralized control, static input/output transformations are applied to decouple the plant dynamics, yielding a decoupled plant model $G(s)$ as shown in \eqref{eqn:G_decp} and the block diagram in Fig.~\ref{fig:control_diagram}.

The second step of the inner loop solves a robust bandwidth-optimal control problem, formulated as:
\begin{align} \label{eqn:opt_form}
\begin{split}
    \max_{\theta_c \in \mathbb{R}^m} ~~~&\omega_{bw},
\\
    \mathrm{s.t.}~~~&\| S(\theta_c) \| _{\infty} \leq S_{max}, 
\\
                    &\lambda(\theta_c) \leq 0.
\end{split}
\end{align}
Here the objective function is the closed-loop  bandwidth, which is defined as the system's MIMO cross-over frequency, i.e., the first frequency satisfying
\begin{align} \label{eqn:bw_def}
    \underline{\sigma}(\mathcal{L}(j\omega_{bw})) = 1,
\end{align}
where $\mathcal{L}$ is the loop gain of the largely-decoupled MIMO system computed as $\mathcal{L} =\mathcal{GC}$, and $\underline{\sigma}$ represents the minimum singular value of a matrix. 
The robustness constraint is defined on the closed-loop sensitivity function 
$\mathcal{S}=(I+\mathcal{GC})^{-1}$, and $\| \mathcal{S}\|_{\infty}$ is the $\mathcal{H}_{\infty}$-norm of $\mathcal{S}$ computed as
\begin{align} \label{eqn:Hinfnorm}
    \| \mathcal{S}(s)\|_{\infty} = \sup_{\omega \in \mathbb{R}} \Bar{\sigma}(\mathcal{S}(j\omega)),
\end{align}
where $\Bar{\sigma}$ is the maximum singular value, and $S_{max}$ is the constraint value for $\| S\|_{\infty}$. A typical selection for $S_{max}$ value is 2 in absolute value or 6 dB.  $\theta_c$ denotes the controller design parameters, and $\lambda(\theta_c)$ represents other control system design constraints. 
While the H-infinity norm constraint of sensitivity function generally guarantees the closed-loop stability against multiplicative input uncertainty, extra robust performance requirements can be embedded in $\lambda$ in a mixed-sensitivity manner.

Given $G(s)$, the objective and constraints in \eqref{eqn:opt_form} are analytic functions of the controller parameters, so a gradient-based method can be used. 
However, both the objective and the constraints are nonsmooth, and the program is nonconvex for the fixed-structure controller. Problem \eqref{eqn:opt_form} is therefore a nonsmooth, nonconvex constrained optimization problem, a class known to be difficult to solve \cite{curtis2012sequential}. We adopt the nonsmooth-optimization-based robust bandwidth optimal control approach from our prior work \cite{wu2024nonsmooth} and solve \eqref{eqn:opt_form} with the GRANSO solver (v1.6.4 in MATLAB), which requires descent directions of the objective and constraint functions at each iteration. Their computation is summarized below; full derivations are given in \cite{wu2024nonsmooth}.

Both $\omega_{bw}$ and $\|\mathcal{S}\|_{\infty}$ are defined through singular values of frequency responses that depend analytically on $\theta_c$. For a complex matrix $A=U\Sigma V^{*}$, the derivative of its $i$-th singular value with respect to a real parameter $p$ is \cite{mukhopadhyay1982application}
\begin{align} \label{eqn:sigma_A_p}
    \frac{\partial \sigma_i}{\partial p} = \mathrm{Real}\Big[u_i^* \frac{\partial A}{\partial p}v_i\Big],
\end{align}
where $u_i$ and $v_i$ are the $i$-th columns of $U$ and $V$. 
Let $\sigma_l$, $l=1,\dots,k$, denote the smallest singular value of $\mathcal{L}(j\omega_{bw},\theta_c)$ counted with its multiplicity $k$. Applying \eqref{eqn:sigma_A_p} and the implicit function theorem to \eqref{eqn:bw_def} gives the subgradients of $\omega_{bw}$ with respect to each element $\theta_{ci}$ of $\theta_c$:
\begin{align} \label{eqn:L_sv_g}
    g_{l,i} = -\,\mathrm{Real}\Big[u_l^*\mathcal{G}\frac{\partial \mathcal{C}}{\partial \theta_{ci}}v_l\Big] \Big/ \mathrm{Real}\Big[u_l^*\frac{\partial \mathcal{L}}{\partial \omega}v_l\Big],
\end{align}
evaluated at $\omega=\omega_{bw}$. Similarly, assume $\|\mathcal{S}\|_{\infty}$ is attained at a finite set of frequencies $\{\omega_1,\dots,\omega_r\}$, each with a simple maximum singular value, which is the typical case in practice. Since $\partial\mathcal{S}/\partial\theta_{ci}=-\mathcal{S}\mathcal{G}\,(\partial\mathcal{C}/\partial\theta_{ci})\,\mathcal{S}$, the subgradients of $\|\mathcal{S}\|_{\infty}$ are \cite{giesy1993h}
\begin{align}\label{eqn:sub_S} 
    h_{l,i} = -\,\mathrm{Real}\Big[{u}^{S*}_{l}\mathcal{S}\mathcal{G}\frac{\partial \mathcal{C}}{\partial \theta_{ci}}\mathcal{S}{v}^S_{l}\Big]_{\omega=\omega_l},  
\end{align}   
where ${u}^S_{l}$ and ${v}^S_{l}$ are the singular vectors associated with the maximum singular value of $\mathcal{S}(j\omega_l,\theta_c)$. 
The sub-differentials of $\omega_{bw}$ and $\|\mathcal{S}\|_{\infty}$ are the convex hulls of $\{g_l\}_{l=1}^{k}$ and $\{h_l\}_{l=1}^{r}$, respectively, and the steepest descent directions $d^{bw}$ and $d^{S}$ are their minimum-norm elements. Each is obtained from a small quadratic program, e.g., for the objective,
{\setlength{\mathindent}{2pt}
\begin{align} \label{eqn:qp_obj}
\setlength{\mathindent}{0pt}d^{bw} = \sum_{l=1}^k \lambda_l^* g_l, \quad \lambda^* = \arg\min_{\lambda\in\mathbb{R}_+^k,\ \sum_l \lambda_l = 1}\Big\|\sum_{l=1}^k \lambda_l g_l\Big\|_2,
\end{align}}
\noindent and analogously for $d^{S}$ with $h_l$. These descent directions are provided to GRANSO at each iteration.


The optimal solution obtained from GRANSO is typically a local optimum due to its quasi-Newton characteristics. To prevent convergence to a local optimum, we adopt a multi-start strategy, where \eqref{eqn:opt_form} is solved by using various initializations of $\theta_c$ and different solver hyperparameters of GRANSO. All initial $\theta_c$  are chosen to ensure closed-loop stability, which can be achieved by selecting sufficiently small $\theta_c$ as the diagonal channels are largely decoupled and behave as pure mass or stiffness in the low-frequency range. In addition, the GRANSO hyperparameters $c_{\mu}$ and $c_{v}$ for steering constraint penalty parameters are selected with different levels. 
Finally, the optimal $\omega_{bw}^*$ and optimizer $\theta_{c}^*$ among the solutions from all starting points are selected as the solution for the inner loop, which is returned to the outer loop to serve as one of the multi-objective outputs.









\subsection{Outer Loop Algorithm} \label{sec:outer_loop}

The outer loop of the nested CCD (Fig.~\ref{fig:nested_diagram}) solves the multi-objective hardware design optimization problem. For the values of $n_u$, $n_y$, and $n$ in a given scenario, it is formulated with respect to the structural and electromagnetic design parameters $\theta_o=\theta_p \cup \theta_{em}$ as
\begin{equation}
    \begin{aligned}  \label{eqn:outer_loop}
        \min_{\theta_o} &\quad f_1(\theta_o)=-a_m(\theta_o),~f_2(\theta_o)=-\omega_{bw}^*(\theta_o), \\
        \text{s.t.} ~\quad  & \quad \quad \quad \quad \theta_{min} \leq \theta_o \leq \theta_{max}.
    \end{aligned}
\end{equation}
Here, $\theta_{min}$ and $\theta_{max}$ are the bounds of the hardware design parameters, $\omega_{bw}^*$ is the maximum achievable control bandwidth, and $a_m=F_{max}/m_{stage}$ is the maximum achievable acceleration, where $F_{max}$ is the maximum thrust force in one horizontal direction and $m_{stage}$ is the mass of the moving stage. 

\begin{remark} \label{rem:1}
The second objective in \eqref{eqn:outer_loop} replaces the control bandwidth $\omega_{bw}$ with the \emph{maximum achievable control bandwidth} $\omega_{bw}^*$, obtained by solving the inner-loop optimization problem. This formulation treats $\omega_{bw}^*(\theta_o)$ as a black-box function of the outer-loop design parameters $\theta_o$, which is valid under the assumption that, for a fixed inner-loop algorithm and parameter bounds, the achievable closed-loop bandwidth depends uniquely on the hardware design. 
\end{remark}

Because the stage exhibits continuum dynamics, neither objective in~\eqref{eqn:outer_loop} can be expressed analytically in terms of the decision variables. 
The maximum achievable control bandwidth $\omega_{bw}^*(\theta_o)$ is computed by the inner-loop algorithm (Section~\ref{sec:inner_algorithm}), and the acceleration $a_m$ by FE simulations, both of which are computationally expensive.  
Moreover, the gradients of the objectives with respect to the hardware design parameters are not available in closed form, which makes the outer-loop optimization even more challenging. 

To solve \eqref{eqn:outer_loop} efficiently, we use a Gaussian Process (GP) surrogate-assisted multi-objective optimization algorithm that reduces the number of expensive FE evaluations while searching for the global Pareto front. 
For completeness, Section~\ref{sec:related_surrogate} briefly reviews GP surrogate models and their use in multi-objective optimization, and Section~\ref{sec:outer_loop_formulation} presents the outer-loop algorithm of the proposed framework. 


\subsubsection{Surrogate-assisted Optimization and CCD} \label{sec:related_surrogate}


\begin{figure*}
\centering
\subfloat{
\includegraphics[trim={0mm 0mm 0mm 0mm},clip,width =1.9\columnwidth, keepaspectratio=true]{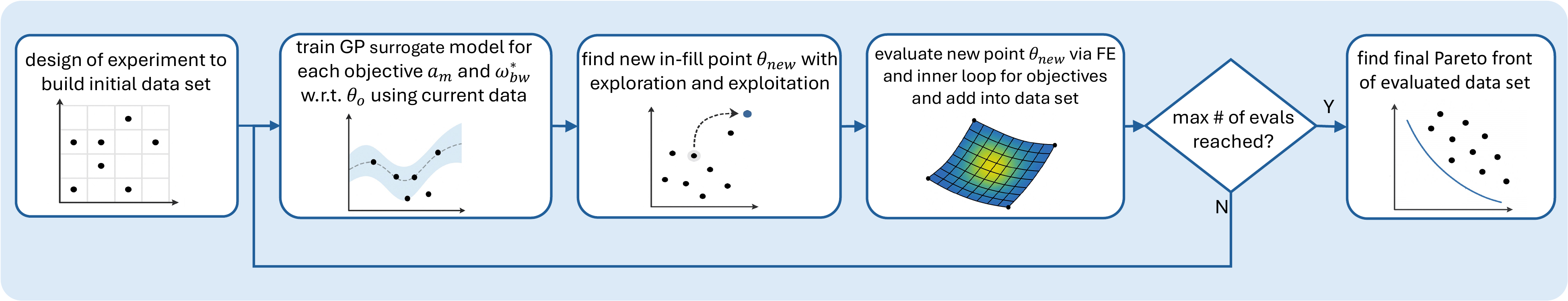}}
\vspace{-2mm}
\caption{Diagram for outer-loop GP surrogate multi-objective optimization flowchart.}
\vspace{-6mm}
\label{fig:outer_loop_flowchart}
\end{figure*}


Surrogate models have emerged as a powerful tool for addressing computational challenges in multi-objective optimization, particularly when evaluating objectives is expensive or time-consuming. By constructing an approximation of the true objectives, enabling efficient exploration of the design space. Polynomials, radial basis functions, and neural networks, among others, have been used for this purpose in engineering design. 

In this work, Gaussian Processes (GPs) are used as surrogates for the outer-loop objectives. A GP defines a distribution over functions and is fully characterized by its mean function $m(x)$ and covariance (kernel) function $k(x,x')$, i.e., $y(x)\sim GP\big(m(x),k(x,x')\big)$. The mean can be set to zero without loss of generality \cite{schulz2018tutorial}, while the kernel measures the similarity between function values at two inputs. 
The Mat\'ern kernel family, whose smoothness parameter $v$ makes the kernel $\lceil v \rceil-1$ times mean-square differentiable, is well suited to capturing nonsmooth objectives. For example, for $v=3/2$,
\begin{align}
    k_{v=3/2}(x,x') &= \sigma_f^2 (1+\sqrt{3}r) \mathrm{exp}(-\sqrt{3}r), \label{eqn:matern_3}
\end{align}
where $\sigma_f^2$ is the output variance and $r=\sqrt{\sum_{m=1}^d\frac{(x_m-x'_m)^2}{\sigma_m^2}}$, with a separate length scale $\sigma_m$ for each input dimension (automatic relevance determination). The hyperparameters $\sigma_f$ and $\sigma_m$ are trained by maximum likelihood or maximum a posteriori estimation, and predictions at new points follow from Bayes' rule. A key advantage of GPs is that they provide both a predicted value and its uncertainty at any input, which forms the foundation of surrogate-assisted optimization.

GP surrogate assisted optimization, also known as the Bayesian optimization, selects new infill points by balancing exploitation of regions with good predicted performance against exploration of regions with high uncertainty, e.g., via probability of improvement or expected improvement in the single-objective case. In the context of CCD, Deese et al.~\cite{deese2021gaussian} used a GP surrogate with batch Bayesian optimization in the outer loop of a nested framework, together with a second GP in the inner loop to adapt control parameters, but considered only a single objective. 
Generating Pareto fronts instead requires multi-objective acquisition criteria, such as hypervolume improvement or inverted generational distance~\cite{chugh2019survey}, which reward both the convergence and the diversity of candidate solutions in the objective space.



\subsubsection{Outer-Loop Algorithm: GP-Assisted Multi-Objective Optimization}\label{sec:outer_loop_formulation}
In the proposed nested CCD framework, the outer-loop optimization problem~\eqref{eqn:outer_loop} is solved using a general GP surrogate-assisted multi-objective optimization strategy, whose flowchart is shown in Fig.~\ref{fig:outer_loop_flowchart}. 
The algorithm begins with a design of experiments (DOE) that generates an initial set of design points within the prescribed bounds of the hardware design space; typical DOE methods include D-optimal design \cite{de1995d} and Latin hypercube sampling \cite{loh1996latin}. For each sampled point, the objectives are evaluated through structural and electromagnetic FE simulations together with the inner-loop optimization, forming the initial dataset. 
From this dataset, two GP models are trained to approximate the two objectives: the stage acceleration capability $a_m$ and the maximum achievable closed-loop bandwidth $\omega_{bw}^*$. Using these surrogates, an acquisition algorithm searches for a new infill point $\theta_{new}$ that balances exploitation of promising regions with exploration of uncertain regions in pursuit of the global optimum. The new design point is then evaluated with the full FE simulations and inner-loop procedure, the results are added to the dataset, and the GP models are updated to identify the next infill point. This procedure repeats until the maximum number of function evaluations is reached. Finally, the Pareto front, which represents the trade-off between acceleration and control bandwidth under the given design constraints, is extracted from the evaluated dataset.



 


\section{Cantilever Beam Case Study Evaluation}   \label{sec:cantilever}


To test the effectiveness of the proposed CCD framework, determine a practical hyperparameter tuning strategy, and validate the accuracy of FE-based modeling for systems with continuum dynamics, we first apply the framework to a simple cantilever beam case study. Despite its simplicity, the beam exhibits continuum dynamics with multiple resonances that closely mimic those of a practical precision motion system, making it a valuable testbed for the proposed framework. This section first defines the case study problem in Section~\ref{sec:cantilever_definition},  and then presents the CCD implementation in Section~\ref{sec:cantilever_CCD}. Finally, the simulation results and experimental evaluation are discussed in Section~\ref{sec:cantilever_results}. 


\subsection{Case Study Overview and Design Parameters}\label{sec:cantilever_definition}

\begin{figure}
\centering
\includegraphics[trim={0mm 0mm 0mm 0mm},clip,width =0.85\columnwidth, keepaspectratio=true]{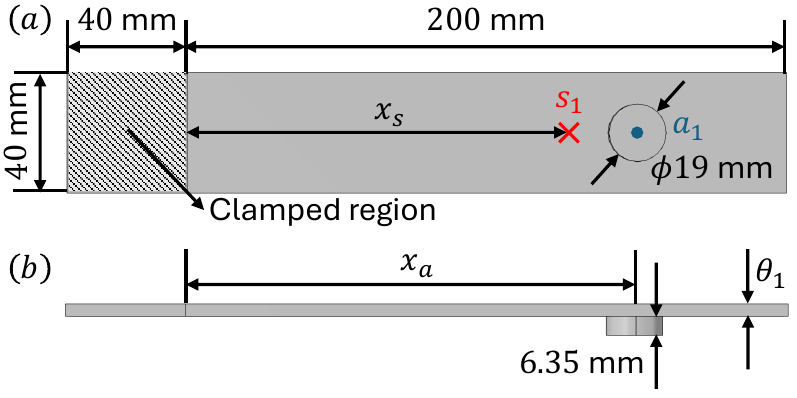}
\vspace{-2mm}
\caption{Cantilever beam parameterization. (a) Top view. (b) Side view. }
\label{fig:Beam_parameter}
\end{figure}

Fig.~\ref{fig:Beam_parameter} illustrates the parameterization of the cantilever beam system being considered in this work. The beam is made of  6061-T6 aluminum alloy, with a width of 40~mm, a clamped region of 40~mm, and an active length of 200~mm. The beam thickness is a design variable, denoted $\theta_1$. A cylindrical permanent magnet (PM) with a diameter of 19.05~mm (3/4 inch) and a thickness of 6.35~mm (1/4 inch) is attached underneath the beam at a distance $x_a$ from the clamped edge and provides a vertical actuation force at point $a_1$. 
 An eddy current non-contact displacement sensor  (Kaman SMT-9700) measures the beam's vertical displacement at point $s_1$, located at a distance $x_s$ from the clamped edge. Because the actuator location $x_a$ determines where the magnet is mounted on the beam and therefore strongly influences the structural dynamics, we made a modification for the nested CCD framework to include the magnet location parameter $x_a$ in the hardware design parameters. The outer-loop design variables are thus $\theta_o=[\theta_1,x_a]^{\top}$, while the inner-loop placement step (Sec.~\ref{sec:inner_placement}) optimizes only the sensor location $\theta_s=x_s$.
 
In this case study, we control the SISO motion channel from actuator $a_1$ to sensor $s_1$ using a fixed-structure controller consisting of a PID controller, a low-pass filter, and a notch filter:
\begin{align}
\medmuskip=0mu
\thinmuskip=0mu
\thickmuskip=0mu
\begin{split}   \label{eqn:PID}
    \mathcal{C}(s) ~~&=~~ C_{\text{PID}}(s)C_{\text{LP}}(s)C_{\text{Notch}}(s), \\
    C_{\text{PID}}(s) ~~&=~~ K_p\Big(\frac{s+\omega_i}{s}\Big)\Big(\frac{s}{\omega_d}+1\Big),\\
    C_{\text{LP}}(s) ~~&=~~ \frac{\omega_{lp}^2}{s^2+2z_{lp}\omega_{lp}s+\omega_{lp}^2},\\
    C_{\text{Notch}}(s) ~~&=~~ \frac{s^2+2\beta_n\zeta_n\omega_{n}s+\omega_{n}^2}{s^2+2\zeta_n\omega_{n}s+\omega_{n}^2}.
\end{split}
\end{align}
The controller parameters in \eqref{eqn:PID} are defined in Table~\ref{table:PID_para}, following the controller design in \cite{butler2011position}. With this parameterization, the three controller design parameters are the desired control bandwidth $\omega_{des}$ and the notch filter depth $\beta_{n}$ and width $\zeta_{n}$, which reduces the number of controller parameters and significantly simplifies the optimization. The notch filter center frequency $\omega_n$ is set to the second resonance frequency.

\begin{table}[t] 
\centering
\vspace{2mm}
\caption{Controller parameters introduced in \cite{butler2011position}. }
\vspace{-2mm}
\label{table:PID_para}
    \begin{center} \begin{small}
        \begin{tabular}{ P{1.2cm} P{4cm}  P{2cm} }
        \hline
        Parameter & Description & Typical Value \\
        \hline
        $\omega_{des}$  & Desired bandwidth [rad/s]  & --  \\
        
        
        
        $\alpha$ & PID frequency ratio  &   3 \\
        
        $m_m$ & Modal inertia  [kg]/[$\rm{kgm^2}$]   &  - \\
        
        $K_p$  &    Proportional gain  & $m_m \omega_{des}^2/\alpha$   \\
        
        $\omega_i$  & Integrator frequency  & $  \omega_{des}/ \alpha^2$  \\
        
        $\omega_d$  & Differentiator frequency  & $\omega_{des}/\alpha$ \\
        
        $\omega_{lp}$  & Low-pass filter frequency &  $  \alpha \omega_{des}$  \\
        
        $z_{lp}$  & Low-pass filter damping ratio  & 0.7\\

        $\beta_{n}$  & Notch filter depth  & [0,1]\\

        $\zeta_{n}$  & Notch filter width  & [0,1]\\

        $\omega_{n}$  & Notch filter center frequency  & -\\
        \hline

        \end{tabular}
    \end{small} \end{center}
\vspace{-6mm}
\end{table}

\subsection{Nested CCD Implementation}\label{sec:cantilever_CCD}

The cantilever beam case study has only one scenario, with $n_u = 1$, $n_y=1$, and $n=0$, and therefore yields a single Pareto front. This section discusses the nested CCD problem formulation and its implementation details. 

\subsubsection{Inner Loop Implementation}  \label{sec:inner_loop_chapter4}
Given the hardware parameters $\theta_o$ from the outer loop, the inner loop uses commercial FE software (COMSOL Structural Mechanics Module) to compute the resonance frequencies and mass-normalized mode shapes of the beam. The number of flexible modes considered is $m = 10$, and a modal damping ratio of $\zeta=0.0005$ is assumed for all modes. The feasible region of the sensor placement problem \eqref{eqn:sen_opt} is
\begin{align}
    D_s = \{ 0.1~\mathrm{m}\leq x_{s} \leq 0.195~\mathrm{m}   \}.
\end{align}
Since $n=0$, the first term in \eqref{eqn:sen_opt} vanishes and $\gamma$ only scales the remaining term, so its value has no effect on the optimal placement.

For the given $\theta_o$ and optimal $\theta_s$, the dynamic model of the system is obtained from COMSOL FE simulation. 
The eddy current sensor we selected has a bandwidth of 3~kHz. To account for the sensor bandwidth and additional delay caused by sampling, an equivalent time delay is incorporated into the model using a Pad\'e approximation, yielding the delayed plant model used for controller design.
The bandwidth optimal control problem \eqref{eqn:opt_form} is then solved to obtain the optimal $\theta_c$, with the robustness constraint set to $S_{max} = 4$, a typical value for cantilever beam vibration systems exhibiting ultra-low passive damping. Because the solution returned by GRANSO depends on its hyperparameters and initialization, the multi-start strategy described in Section~\ref{sec:inner_control} is adopted. The steering parameters $c_v$ and $c_{\mu}$ determine how strongly progress toward feasibility is promoted during the solution process. 
In this case study, three sets of steering parameters, $(c_v,c_{\mu})=(0.6,0.4)$, $(0.7,0.3)$, and $(0.95,0.05)$, are combined with two initializations to obtain diverse solutions while keeping the total computation time reasonable. The feasible solution with the highest control bandwidth is selected as the overall optimum.


\subsubsection{Outer Loop Implementation} \label{sec:outer_loop_chapter4} 

The bounds of the outer-loop hardware parameters are
\begin{align}  \label{eqn:beam_hardware_set}
    1~\mathrm{mm}\leq \theta_1 \leq 3~\mathrm{mm},~120~\mathrm{mm}\leq x_a \leq 180~\mathrm{mm}.
\end{align}
Following the procedure in Fig.~\ref{fig:outer_loop_flowchart}, we first use an enhanced stochastic evolutionary algorithm (ESEA) \cite{jin2005efficient} to generate an optimal space-filling Latin hypercube design (LHD) based on the $\phi_p$ criterion as the initial design of experiments. The number of initial design points is set to $n_{ini}=11n_{\theta}-1$ following a rule of thumb \cite{blank2021constrained}, where $n_\theta=2$ is the number of hardware parameters.
For each sampled design point, the beam mass $m_{stage}$ and the dynamic model \eqref{eqn:mech_EOM_1} are obtained from the COMSOL Structural Mechanics Module, 
and the second objective $\omega_{bw}^*$ is evaluated by the inner loop algorithm. 
 
Once the objectives of the $n_{ini}$ initial design points are obtained, the initial GP models are trained for surrogate-assisted optimization. 
To better capture the nonsmoothness of both objective functions, we use a Mat\'ern $3/2$ kernel, which is only once differentiable and thus less smooth than the commonly used Mat\'ern $5/2$ and squared exponential kernels \cite{matern2013spatial}. The GP hyperparameters are trained by maximum a posteriori estimation. 
The Thompson sampling efficient multi-objective optimization (TSEMO) algorithm \cite{bradford2018efficient} is employed for the outer-loop optimization. 
TSEMO trains the GP hyperparameters using the DIRECT algorithm \cite{finkel2003direct}, followed by a local search using \textit{fmincon} in MATLAB. 
Given the trained GP surrogates, TSEMO uses spectral sampling to draw an analytical sample function from the GP of each objective and then applies NSGA-II \cite{deb2002fast} to find the Pareto front of the sampled functions. The candidate that yields the largest hypervolume improvement is selected as the infill point; its objectives are evaluated and added to the dataset. This procedure repeats until the maximum number of function evaluations is reached. Further algorithmic details can be found in \cite{bradford2018efficient}.

\begin{figure}
\centering
\subfloat{
\includegraphics[trim={0mm 0mm 0mm 0mm},clip,width =1\columnwidth, keepaspectratio=true]{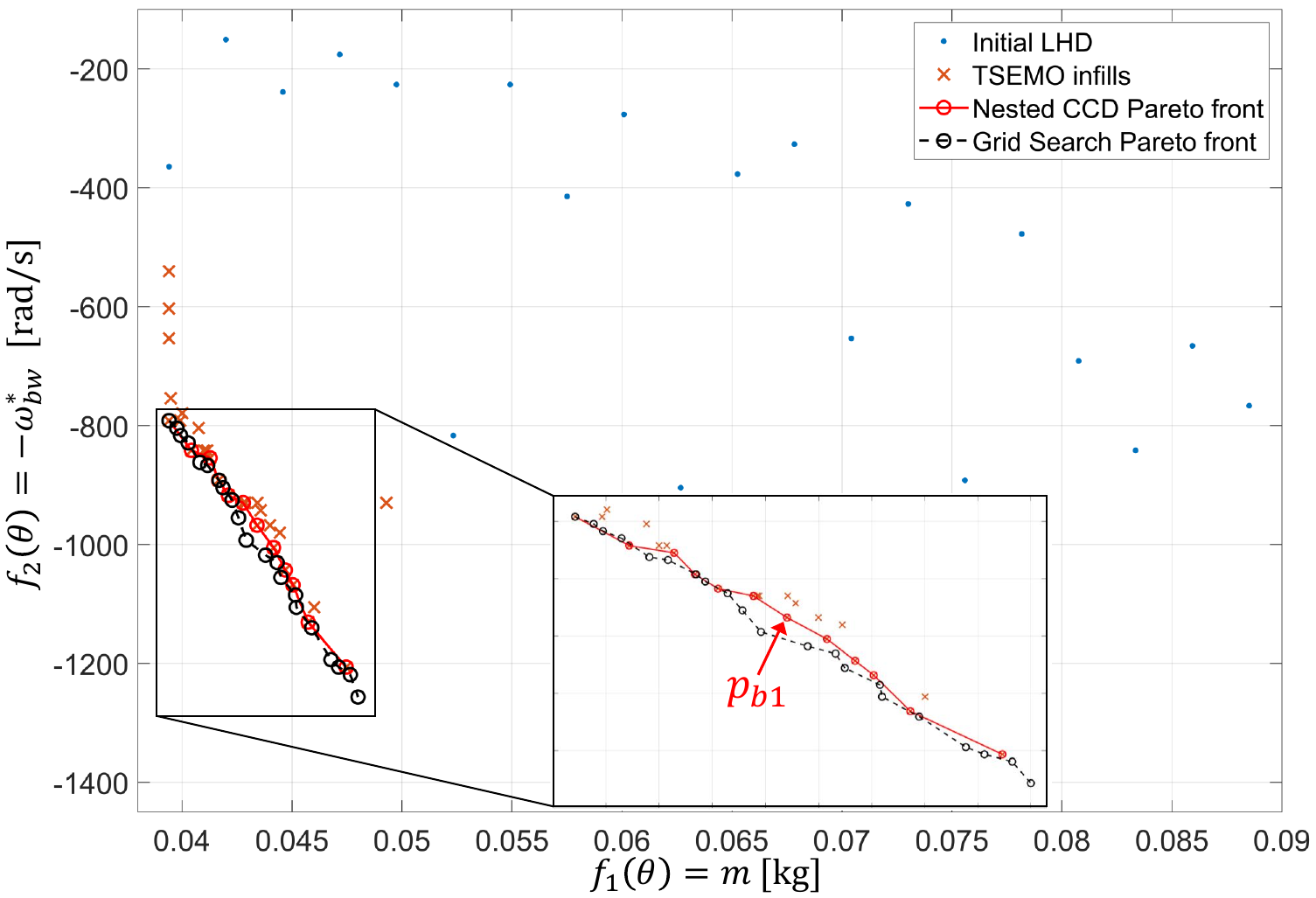}}
\caption{Pareto front obtained by TSEMO for the cantilever beam case study system, compared with the reference Pareto front calculated from grid search. Point $p_{b1}$ is the Pareto-optimal design selected for experimental evaluation.}
\label{fig:pareto_front_beam}
\end{figure} 

\begin{figure}
\centering
\includegraphics[trim={0mm 0mm 0mm 0mm},clip,width = 1.0\columnwidth, keepaspectratio=true]{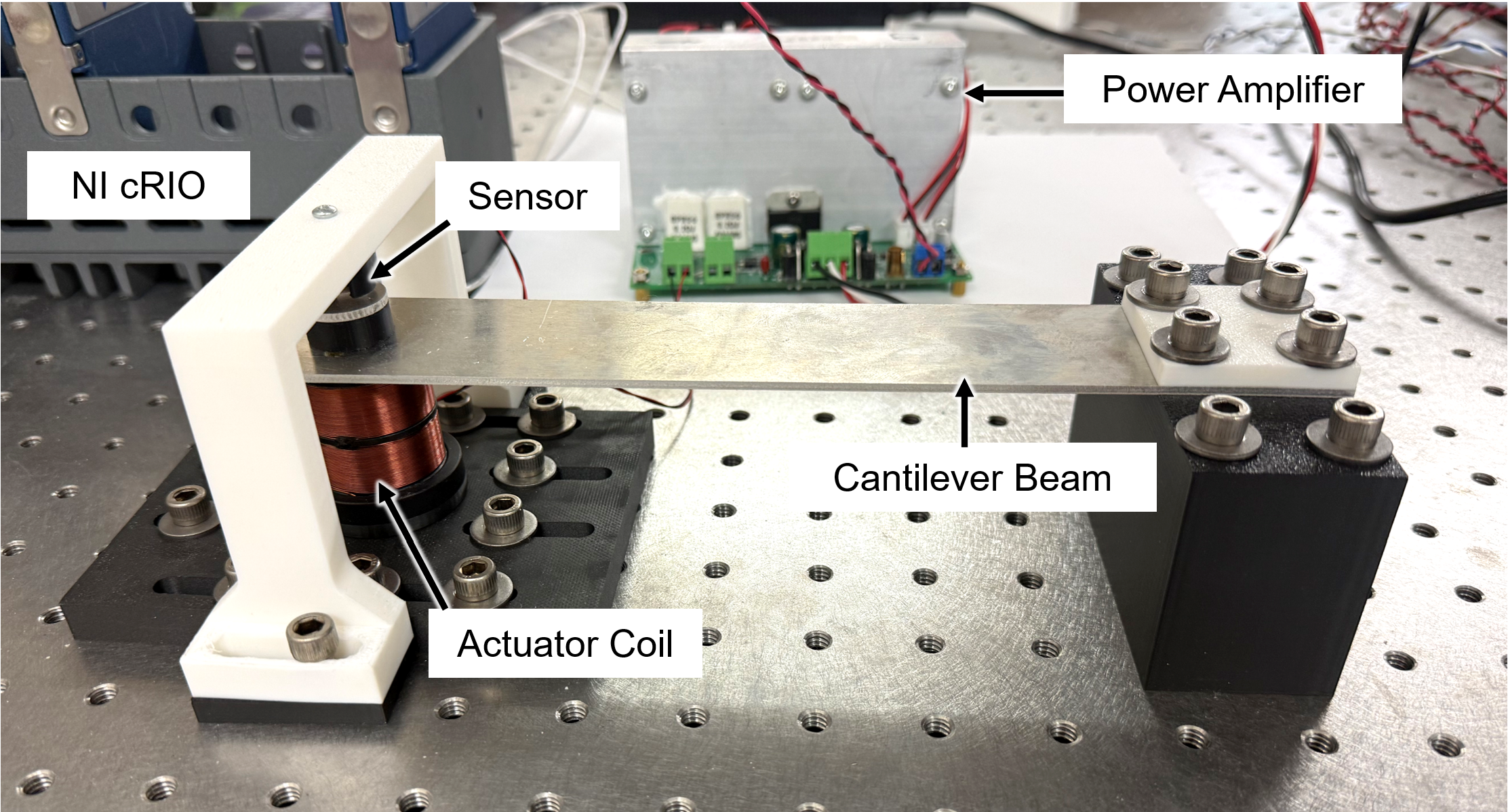}
\vspace{-6mm}
\caption{Cantilever beam hardware setup.}
\label{fig:beam_hardware_chapter4}
\vspace{-2mm}
\end{figure}

\subsection{CCD Results and Experimental Validation}\label{sec:cantilever_results}
Fig.~\ref{fig:pareto_front_beam} shows the Pareto front for the cantilever beam obtained by the proposed nested CCD method. The blue dots represent the 21 initial LHD sample points, the orange crosses denote the 21 infill points generated by TSEMO, and the red circles and line show the final Pareto front at termination. As expected, the results reveal a clear trade-off between beam mass and control bandwidth. 
To assess the quality of the obtained Pareto front using the nested CCD algorithm, a reference Pareto front is constructed by a grid search with 400 uniformly distributed points over the hardware design space \eqref{eqn:beam_hardware_set}. Owing to its high computational cost, such an exhaustive search is feasible only for this two-variable and SISO simple case study. The reference Pareto front is shown by the black circles and dashed line in Fig.~\ref{fig:pareto_front_beam}. 
Notably, the Pareto front from the proposed nested CCD algorithm closely approximates the reference front with only 42 function evaluations, which requires 90\%  reduced computation compared with the grid search.
This close agreement, achieved with substantially fewer function evaluations, demonstrates that the proposed nested CCD algorithm can efficiently identify high-quality Pareto-optimal solutions to the multi-objective hardware-control co-design problem.


To verify the performance of the resulting design, the Pareto-optimal design point $p_{b1}$ is selected for experimental evaluation. Its objective values are $m_{stage}=0.043~\mathrm{kg}$ and $\omega_{bw}^*=154~\mathrm{Hz}$, and its design parameters are a beam thickness of $\theta_1 = 2.02~\mathrm{mm}$ and $x_a=172.6~\mathrm{mm}$. 
Fig.~\ref{fig:beam_hardware_chapter4} shows a photograph of the experimental setup. The beam is laser-cut from a 2~mm-thick aluminum sheet. An N42 PM is attached to the beam at the location given by $x_a$, and an actuation coil placed below the PM is driven by a current-controlled power amplifier. A sensing target is glued to the top of the beam at the optimal location $x_s$, and an eddy current sensor (Kaman SMT-9700) measures its vertical displacement. An NI cRIO-9048 serves as the real-time platform that acquires the sensor measurements, executes the controller, and generates the current command to the amplifier. The control loop runs at 5~kHz sampling rate.  

\begin{figure}
\centering
\includegraphics[trim={0mm 0mm 0mm 0mm},clip,width =1.0\columnwidth, keepaspectratio=true]{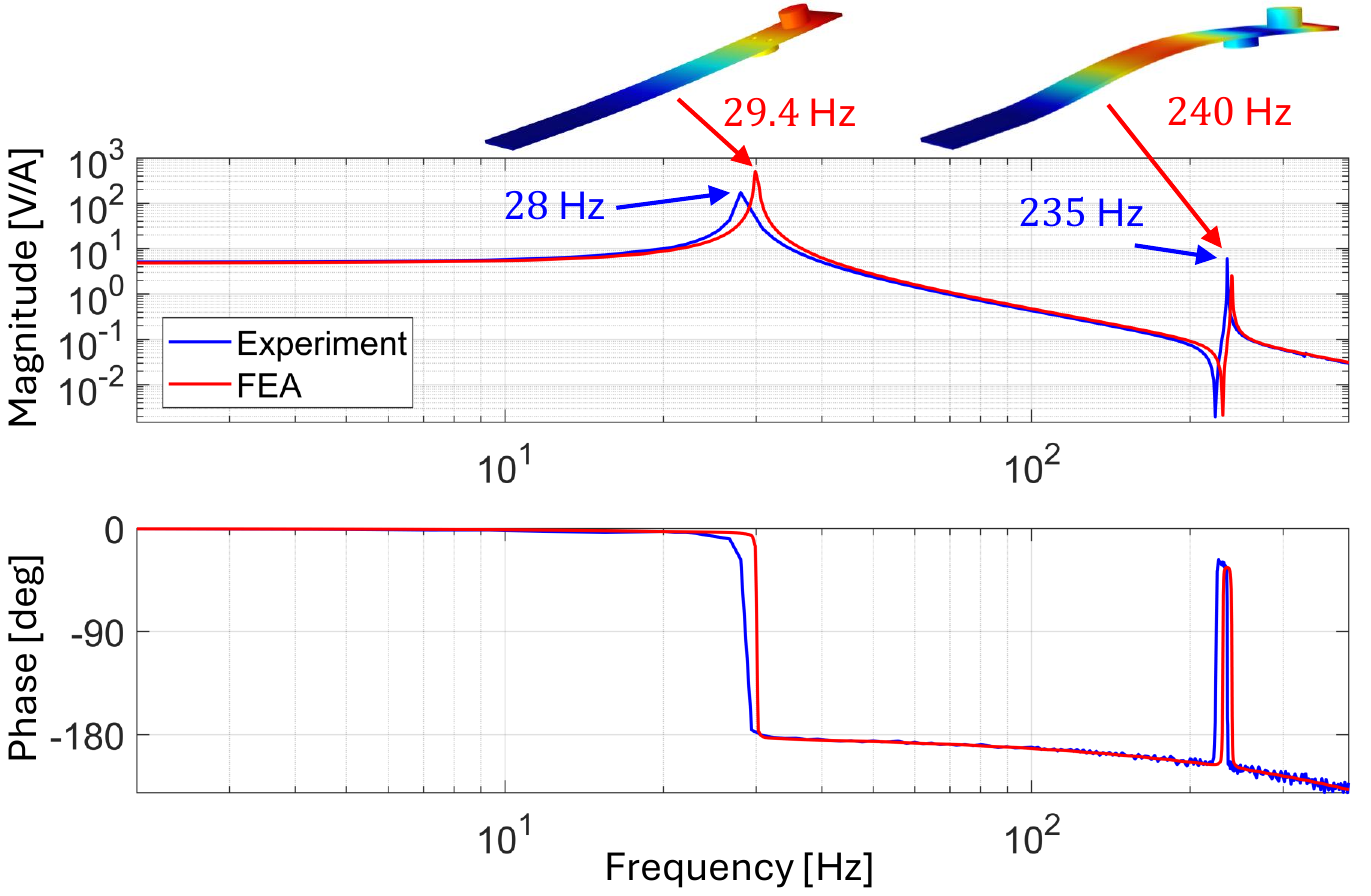}
\vspace{-2mm}
\caption{Experimentally measured and FE-predicted plant frequency responses of the beam.}
\label{fig:beam_model_dsa_chapter4}
\vspace{-2mm}
\end{figure}

To validate the accuracy of the FE-based design, the plant frequency response of the beam setup is measured with a dynamic signal analyzer (DSA) and compared with the FE model in Fig.~\ref{fig:beam_model_dsa_chapter4}, together with the mode shapes of the corresponding resonances. The measured resonance frequencies of both the first and second flexible modes agree well with the FE predictions, confirming FE simulation as an effective  tool for the CCD of systems with continuum structural dynamics.  

\begin{figure}
\centering
\includegraphics[trim={0mm 0mm 0mm 0mm},clip,width =1.0\columnwidth, keepaspectratio=true]{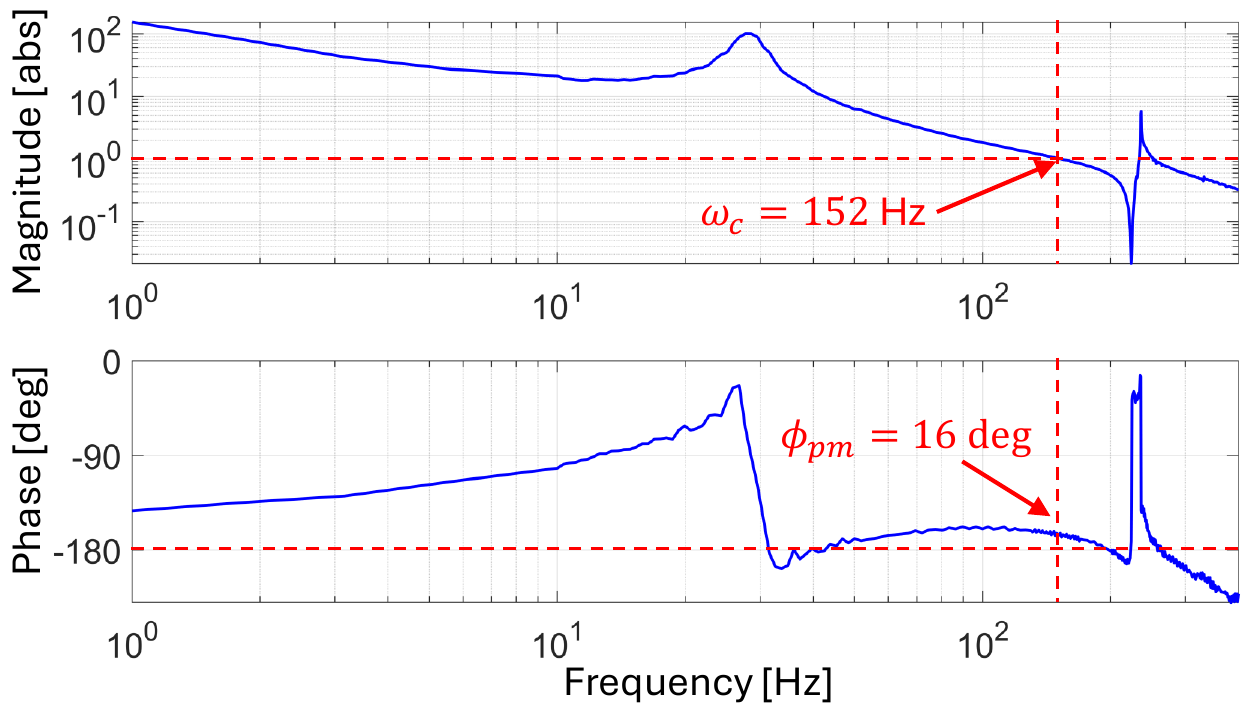}
\vspace{-2mm}
\caption{Experimentally measured loop gain frequency response of the beam.}
\label{fig:beam_LP_dsa_chapter4}
\centering
\includegraphics[trim={0mm 0mm 0mm 0mm},clip,width =1.0\columnwidth, keepaspectratio=true]{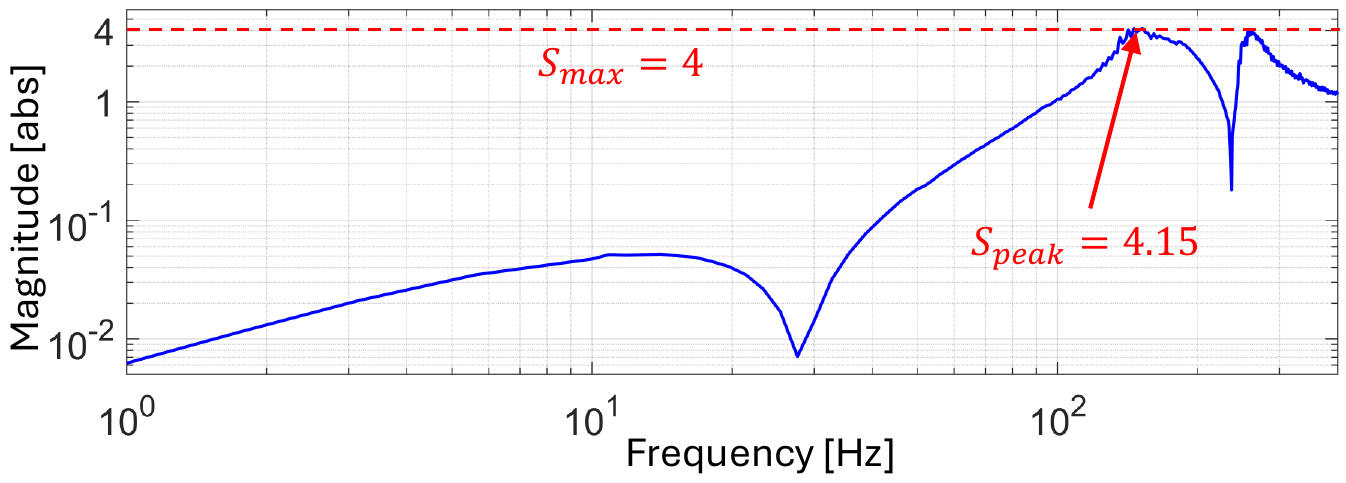}
\vspace{-6mm}
\caption{Experimentally measured sensitivity magnitude frequency response of the beam.}
\label{fig:beam_sensitivity_dsa_chapter4}
\vspace{-2mm}

\end{figure}

Based on the measured frequency response, the controller \eqref{eqn:PID} optimized by the inner loop is slightly modified for real-time implementation: the notch filter center frequency is changed to $\omega_n = 235~\mathrm{Hz}$, while the other optimal controller parameters are obtained from the CCD algorithm:  $\omega_{des} = 142~\mathrm{Hz}$, $\beta_n=0.24$, and $\zeta_n=0.03$.
Fig.~\ref{fig:beam_LP_dsa_chapter4} shows the experimentally measured loop gain frequency response. The achieved control bandwidth is $152~\mathrm{Hz}$, closely matching the $154~\mathrm{Hz}$ predicted by the proposed CCD framework. The measured sensitivity magnitude is shown in Fig.~\ref{fig:beam_sensitivity_dsa_chapter4}. 
It remains below the prescribed limit of $S_{max}=4$ over nearly the entire frequency range, with a single peak of $S_{peak} = 4.15$ caused mainly by the slight discrepancy between the FE model and the physical system. 
Collectively, these experimental results validate that the proposed nested CCD framework accurately predicts the achievable control bandwidth while maintaining the desired level of closed-loop robustness.


\section{CCD for Over-Actuated Precision Stage}   \label{sec:simulation_results}
To evaluate the applicability of the proposed surrogate-assisted nested CCD framework to practical precision stages with complex MIMO dynamics, this section applies it to the hardware-control co-design of a magnetically levitated planar precision stage prototype. Section~\ref{sec:flexstage_intro} introduces the case study system, Section~\ref{sec:flexstage_CCD} presents the CCD implementation details, and Section~\ref{sec:flexstage_sim} discusses the simulation results. 

\subsection{FleXstage Overview and Design Parameters}\label{sec:flexstage_intro}

\begin{figure}
\centering
\subfloat[\label{1a}]{%
       \includegraphics[trim={0mm 0mm 0mm 0mm},clip,width =0.52\columnwidth, keepaspectratio=true]{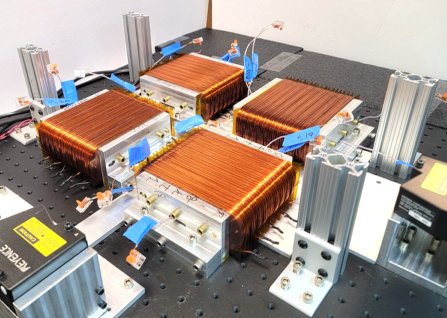}}
\hfill
\subfloat[\label{1b}]{%
       \includegraphics[trim={0mm 0mm 0mm 0mm},clip,width =0.46\columnwidth, keepaspectratio=true]{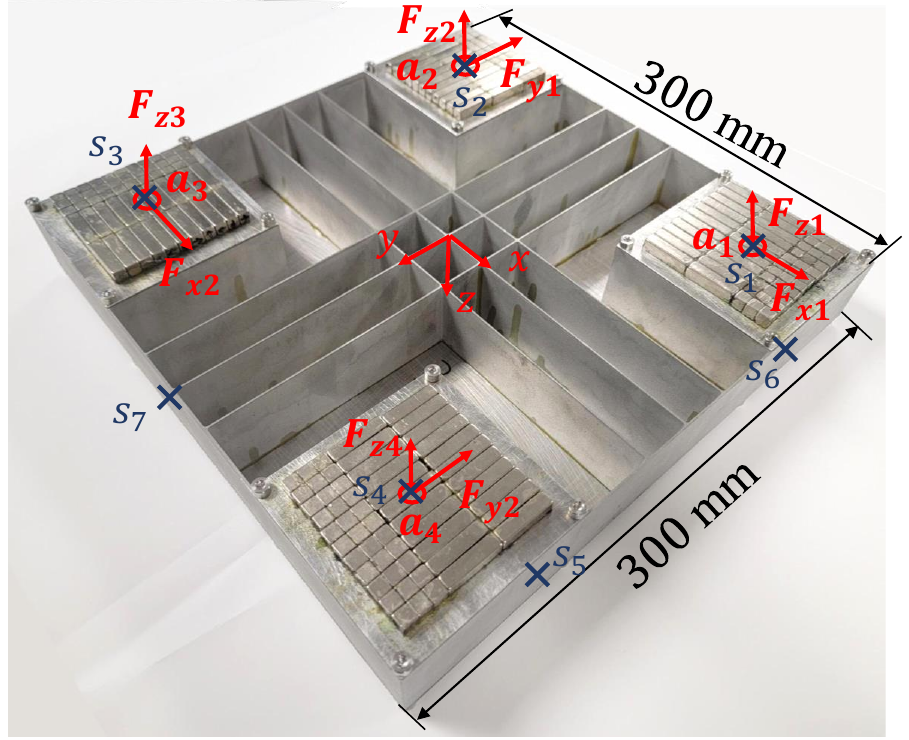}}
\vspace{-2mm}
\caption{Photos of the \textit{FleXstage} prototype. (a) Stator assembly. (b) Moving stage with sensor locations and actuation forces labeled. Figures from \cite{wu2025transcending}. }\label{fig:stage_photo}
\vspace{-2mm}

\centering
\includegraphics[trim={0mm 0mm 0mm 0mm},clip,width =1.0\columnwidth, keepaspectratio=true]{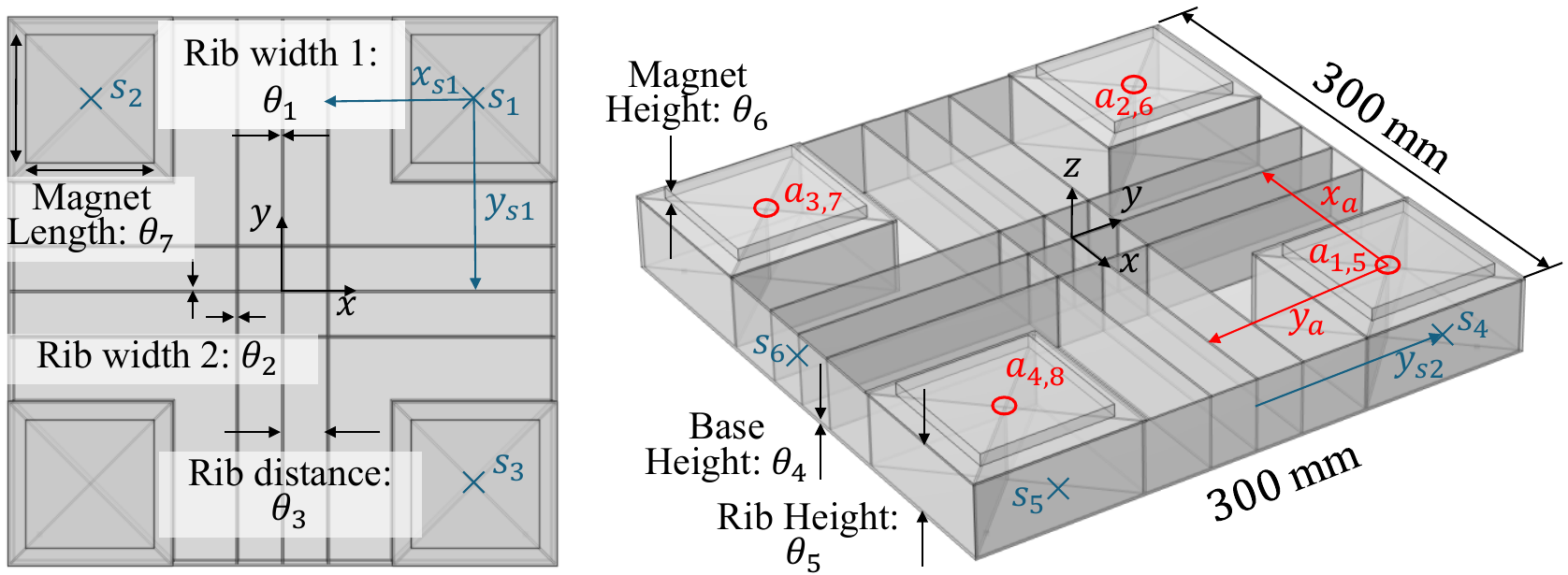}
\vspace{-2mm}
\caption{Moving stage parameterization with $n_u=8, n_y=6$ and $n=0$.}
\label{fig:stage_para_n_6}
\end{figure}

Fig.~\ref{fig:stage_photo} shows photographs of the case study system, referred to as the \textit{FleXstage}. 
As shown in Fig.~\ref{fig:stage_photo}b, the moving stage of the planar motor consists of a main structural body and four Halbach permanent magnet (PM) arrays, with four stator units placed underneath the corresponding PM arrays. Each stator unit uses a two-phase winding, and the stator currents interact with the PM magnetic field across a uniform air gap 
to generate a normal levitation force and a shear thrust force on the moving stage. This configuration yields eight independently controlled actuation forces, indicated in Fig.~\ref{fig:stage_photo}b, which serve as the control inputs for the stage's rigid-body motion and selected flexible modes. With the number of independently controlled forces more than the number of rigid-body degrees-of-freedom (DOFs), the stage is considered \textit{over-actuated}. 
In addition, non-contact displacement sensors, such as eddy current sensors or laser interferometers, measure both the rigid-body displacements and the local deformations of the moving stage for feedback control. Unlike the actuators, which must be located at the stage corners, the sensors have greater placement flexibility and can therefore be co-optimized in the design process. Further details on the \textit{FleXstage} prototype are given in \cite{wu2025transcending}.

\begin{figure}
\centering
\subfloat{
\includegraphics[trim={0mm 0mm 0mm 0mm},clip,width =1.0\columnwidth, keepaspectratio=true]{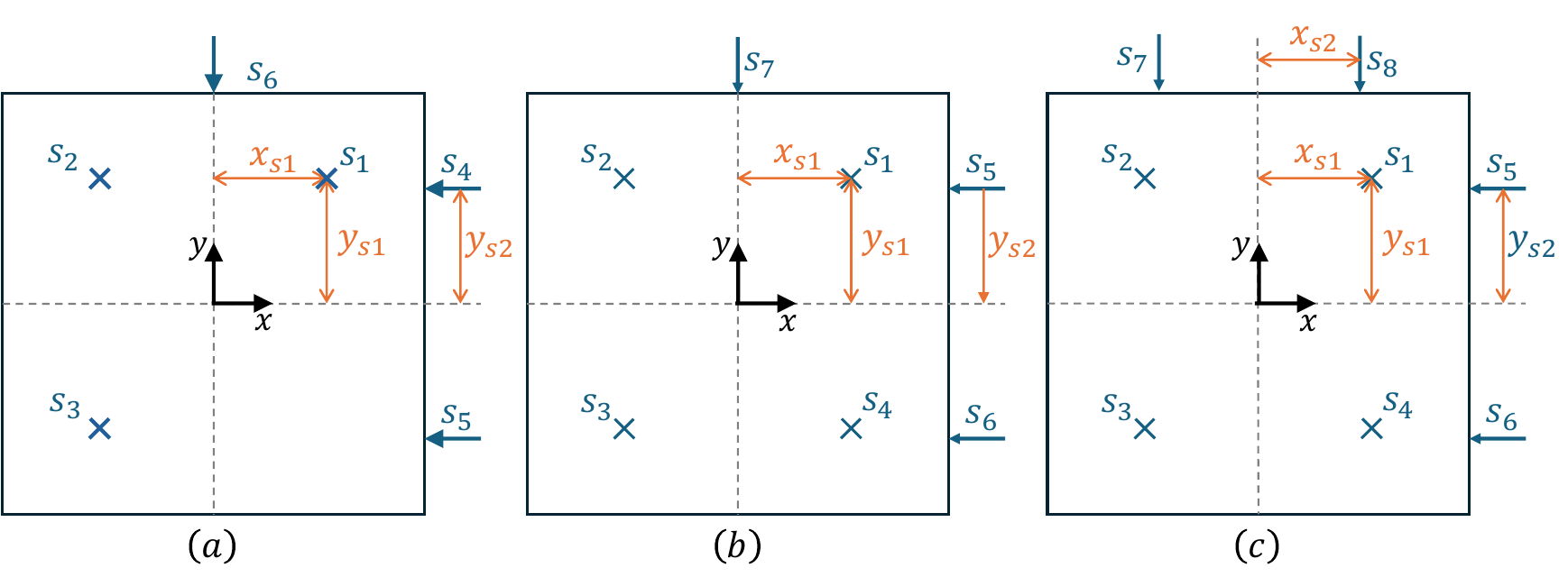}}
\vspace{-2mm}
\caption{Sensor placement parameterization and degree of over-actuation with (a) $n_y=6$. (b) $n_y=7$. (c) $n_y=8$. }
\vspace{-4mm}
\label{fig:sensor_placement}
\end{figure}

\subsubsection{Hardware Design Parameter Definition}\label{sec:flexstage_hw}
Fig.~\ref{fig:stage_para_n_6} illustrates the parameterization of the moving stage for $n = 0$. The stage adopts a ribbed structure with a top plate and is fabricated from 7075 aluminum alloy. Four neodymium Halbach PM arrays are mounted at the corners of the stage's bottom surface. The stage geometry is defined by seven parameters: $\theta_1$--$\theta_5$ describe the rib and top plate geometry, while $\theta_6$ and $\theta_7$ specify the height and length of the magnet arrays, respectively. 
Assuming a fixed air gap, a given stator current density limit, and sufficiently thick coil windings, the electromagnetic design parameters are $\theta_{em}=[\theta_6,\theta_7]^{\top}$. 
The eight actuation forces are applied at the centers of the magnet arrays at the stage corners, and the actuator location is parameterized as $\theta_a={[x_a,y_a]^\top}$. Because the actuator location significantly influences the structural dynamics, it is included in the structural design parameters, giving the full set $\theta_p = [\theta_1,\cdots,\theta_7,\theta_a^{\top}]^{\top}$. 

Three sensor configurations, with $n_y=6$, $7$, and $8$ sensors, are considered in this study, as shown in Fig.~\ref{fig:sensor_placement}. All configurations keep the sensor placement symmetric, which is essential for effective decoupling in high-precision motion systems. In the six-sensor configuration (Figs.~\ref{fig:stage_para_n_6} and \ref{fig:sensor_placement}a), sensors $s_{1}$--$s_3$ measure vertical displacements, while $s_{4}$--$s_6$ measure horizontal displacements. The vertical sensor locations are described by two parameters, $x_{s1}$ and $y_{s1}$, and the horizontal sensor locations by $y_{s2}$, so that $\theta_s=[x_{s1},y_{s1},y_{s2}]^{\top}$. In the seven-sensor configuration (Fig.~\ref{fig:sensor_placement}b), a fourth vertical sensor is added, so that $s_1$--$s_4$ measure vertical displacements and $s_5$--$s_7$ measure horizontal displacements, with the same placement parameters $\theta_s=[x_{s1},y_{s1},y_{s2}]^{\top}$. In the eight-sensor configuration (Fig.~\ref{fig:sensor_placement}c), a fourth horizontal sensor is added, and the horizontal sensors $s_7$ and $s_8$ are placed symmetrically at a distance $x_{s2}$ from the $y$-axis, giving $\theta_s=[x_{s1},y_{s1},x_{s2},y_{s2}]^{\top}$.

\subsubsection{Controller Design Parameter Definition}

As discussed in Section~\ref{sec:problem_statement}, the plant dynamics of the planar stage are decoupled into $6+n$ channels, as illustrated in Fig.~\ref{fig:control_diagram}, 
and a SISO controller is used for each channel. In this work, the controller $\mathcal{C}_k(s)$ for the $k$-th channel, $k = 1, \dots, 6+n$, adopts the fixed structure in \eqref{eqn:PID} without the notch filter, i.e., a PID controller in series with a low-pass filter, parameterized as in Table~\ref{table:PID_para}. 
The desired control bandwidth $\omega_{\text{des}}$ is therefore the only controller design parameter for each channel, making a total of $6+n$ controller parameters to be optimized. The decentralized controller $\mathcal{C} \in \mathbb{C}^{(6+n)\times(6+n)}$ is then assembled as $\mathcal{C}(s)=\mathrm{diag}\{\mathcal{C}_1(s),\dots,\mathcal{C}_6(s),\mathcal{C}_{7}(s),\dots,\mathcal{C}_{6+n}(s)\}$.




        
        
        
        
        
        
        
        
        


\subsection{Nested CCD Implementation for FleXstage}\label{sec:flexstage_CCD}
The FleXstage prototype features eight actuation forces that simultaneously levitate the moving stage and generate in-plane thrust, which fixes the number of actuators at $n_u = 8$. 
The number of sensors $n_y$ and the number of actively controlled flexible modes $n$ are therefore the discrete design variables of the outermost layer of the nested framework, and each combination defines a distinct \textit{design scenario}. Because the stage's rigid-body motion must be regulated by closed-loop control and the actuators are arranged symmetrically, only $n = 0$ (only rigid-body motion is controlled) and $n = 1$ (one flexible mode of the stage is also regulated via over-actuation) are considered. Using the sensor configurations defined in Fig.~\ref{fig:sensor_placement}, the three scenarios considered in this study are: 
\begin{enumerate}[leftmargin=*]\setlength\itemsep{0pt}
    \item $n_y=6,n=0$: Only the rigid-body motion is controlled, and the number of sensors equals the number of decoupled control channels.
    \item $n_y=7,n=1$: The first flexible mode is actively regulated by feedback control together with the rigid-body modes, and one sensor measurement is used for each actively controlled DOF.  
    \item $n_y=8,n=1$: The first flexible mode is regulated by feedback control together with the rigid-body modes, and the number of sensors exceeds the number of decoupled control channels by one.
\end{enumerate}

\subsubsection{Inner Loop Implementations}

As in the cantilever beam case study (Sec.~\ref{sec:inner_loop_chapter4}), the inner loop uses COMSOL to compute the resonance frequencies and mass-normalized mode shapes of the moving stage for the hardware parameters $\theta_o$ from the outer loop. Here, $m=30$ flexible modes are considered, and a constant modal damping ratio of $\zeta=0.01$ is assumed for all flexible modes based on experimental observations.

Since the PM array design and placement are handled in the outer loop, step~1 of the inner loop optimizes only the sensor placement. The variables $\theta_s$ defined in Section~\ref{sec:flexstage_hw} specify the sensor locations in the first quadrant of the $xy$-plane, and the remaining sensor locations follow from symmetry. Vertical sensors are placed on the top surface, while horizontal sensors are aligned with the stage's center of gravity (CG). For example, the locations of vertical sensor $s_1$ and horizontal sensor $s_4$ in Fig.~\ref{fig:sensor_placement}a are
\begin{align}
    \theta_{s1} = [x_{s1},y_{s1},0]^{\top},\quad \theta_{s4} = [0.15\mathrm{m},y_{s2},z_{CG}]^{\top},
\end{align}
where $z_{CG}$ is the $z$-coordinate of the CG. The feasible placement domain is
\begin{align} \label{eqn:sensor_placement_feas}
    D_s = \{ 0.08~\mathrm{m}\leq x_{s1},y_{s1},x_{s2},y_{s2} \leq 0.125~\mathrm{m}   \},
\end{align}
where the upper limit accommodates a $\pm25~\mathrm{mm}$ horizontal motion stroke, and the lower limit prevents a short lever arm that would degrade the rotational measurements.

\begin{figure}
\centering
\subfloat{
\includegraphics[trim={0mm 0mm 0mm 0mm},clip,width =0.6\columnwidth, keepaspectratio=true]{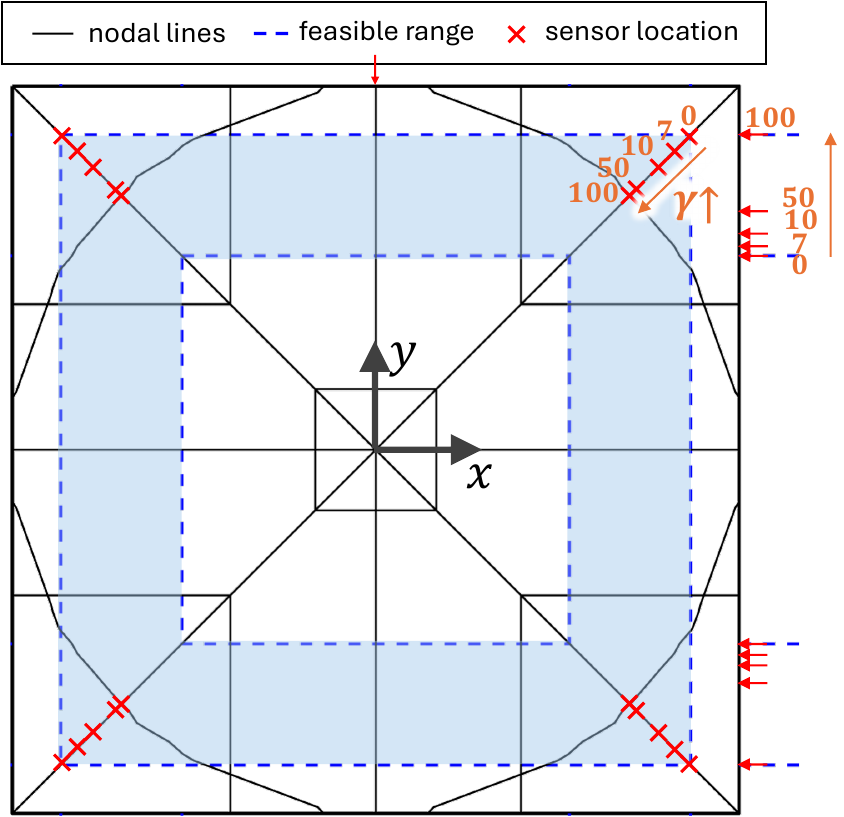}}
\caption{Optimal sensor placement for different values of $\gamma$ in scenario $n_y=7,n=1$. Red crosses and arrows: vertical and horizontal sensors. Black solid lines: nodal lines of the flexible modes. Blue dashed lines: feasible placement region.}
\label{fig:sensor_placement_gamma}
\end{figure} 

In the sensor placement problem \eqref{eqn:sen_opt}, the weighting parameter $\gamma$ balances the need for smaller control gains against reduced coupling between the controlled and uncontrolled modes. Fig.~\ref{fig:sensor_placement_gamma} shows how the optimal sensor locations vary with $\gamma$ for scenario $n_y=7, n=1$, together with the feasible region $D_s$ in \eqref{eqn:sensor_placement_feas} and the nodal lines of the first several flexible modes.
For $\gamma=0$, the sensors lie on the boundary of the feasible region, where the modal displacement of the first flexible mode is maximized. As $\gamma$ increases, the vertical sensors move toward the intersections of the nodal lines of the uncontrolled modes, and the horizontal sensors move closer to the corners. These configurations suppress the high-frequency resonance peaks in the plant frequency response, which allows the controller to achieve a higher bandwidth. Therefore, $\gamma$ should be chosen as large as possible while keeping an acceptable plant magnitude for the actively controlled flexible mode. In our implementation, $\gamma=50$ is used for all scenarios to provide sufficient decoupling while reducing the control gain. 

Using the optimal sensor placement, the state-space model \eqref{eqn:mech_EOM_1} is obtained from COMSOL FE simulation and decoupled using the static input-output decoupling method of \cite{ronde2014model}, extended to include flexible mode active control. Define the separation of system matrices in \eqref{eqn:mech_EOM_1} as 
\begin{align} \label{eqn:assembly_matrices}
    F_a = \begin{bmatrix} F_{a1} \\ F_{a2}   \end{bmatrix} ,\quad H_s = \begin{bmatrix} H_{s1} & H_{s2} \end{bmatrix} ,
\end{align}
where $F_{a1} \in \mathbb{R}^{(6+n)\times n_u}$ and $H_{s1}\in \mathbb{R}^{n_y \times (6+n)}$ are the input and output matrices for rigid-body modes and $n$ actively-controlled flexible modes, respectively; $F_{a2} \in \mathbb{R}^{(m-n-6)\times n_u}$ and $H_{s2}\in \mathbb{R}^{n_y \times (m-n-6)}$ are the input and output matrices for the uncontrolled flexible modes, respectively. Then, the decoupling matrices are selected as 
\begin{align}
    T_u &= F_{a1}^{\dagger}=F_{a1}^{\top}(F_{a1}F_{a1}^{\top})^{-1}, \\
    T_y &= H_{s1}^{\dagger}=(H_{s1}^{\top}H_{s1})^{-1}H_{s1}^{\top},
\end{align}
where $\dagger$ denotes the Moore–Penrose pseudo-inverse of a matrix computed given the dimension $n_u,n_y\geq (6+n)$.

The robust bandwidth optimal control problem \eqref{eqn:opt_form} is then solved for the decoupled plant with a decentralized controller, using $S_{max}=2$, a typical value for precision motion systems \cite{ortega2004systematic}. Using the formulation given in \eqref{eqn:opt_form}, the cross-coupling effects between different motion axes in the statically-decoupled MIMO system are considered, which is essential for robustness of the controller. The GRANSO hyperparameters and multi-start strategy are the same as in Sec.~\ref{sec:inner_loop_chapter4}. 


\subsubsection{Outer Loop Implementations}

\begin{table}[t!] 
\centering
\renewcommand{\arraystretch}{1.0}
\caption{Hardware parameter definition and bounds.}
\label{table:para_bound}
\vspace{-4mm}
    \begin{center} \begin{small}
        \begin{tabular}{  P{0.8cm}  P{2.2cm}  P{2.0 cm} P{2.0 cm}}
        \hline
                          &  Definition   & Lower Bound   & Upper Bound  \\ \hline
           {$\theta_1$}   &  Rib Width 1  & {$1~\mathrm{mm}$}   & {$4~\mathrm{mm}$} \\ 
           {$\theta_2$}   &  Rib Width 2  & {$1~\mathrm{mm}$}   & {$4~\mathrm{mm}$} \\ 
           {$\theta_3$}   &  Rib Distance  & {$10~\mathrm{mm}$}   & {$40~\mathrm{mm}$} \\ 
           {$\theta_4$}   &  Rib Height  & {$20~\mathrm{mm}$}   & {$55~\mathrm{mm}$} \\
           {$\theta_5$}   &  Base Height  & {$0.7~\mathrm{mm}$}   & {$2.5~\mathrm{mm}$} \\
           {$\theta_6$}   &  Magnet Height  & {$4~\mathrm{mm}$}   & {$10~\mathrm{mm}$} \\
           {$\theta_7$}   &  Magnet Length  & {$50~\mathrm{mm}$}   & {$80~\mathrm{mm}$} \\ 
        \hline
        \end{tabular}
            \vspace{-4mm}
    \end{small} \end{center}
\end{table}

Table~\ref{table:para_bound} lists the FleXstage hardware parameters optimized by the outer loop and their bounds. The PM array placement $\theta_a$ is set to $x_a=y_a=0.14-\frac{1}{2}\theta_7$ (in meters), which maximizes the lever arm for the rotational DOFs while leaving space for mounting. The initial design of experiments follows the same method as in Sec.~\ref{sec:outer_loop_chapter4}, with $n_\theta=7$ hardware parameters. For each sampled design point, the COMSOL electromagnetic (EM) module computes the maximum thrust force $F_{max}$ of the linear motor, with an air gap of $g_0=0.7~\mathrm{mm}$, a maximum instantaneous current density of $J=15~\mathrm{A/mm^2}$, and a coil thickness of $t_c=20~\mathrm{mm}$. 
The stage mass $m_{stage}$ and the dynamic model \eqref{eqn:mech_EOM_1} are obtained from the COMSOL Structural Mechanics Module, giving the first objective $a_m=F_{max}/m_{stage}$, while the second objective $\omega_{bw}^*$ is evaluated by the inner loop. After the initial design points are evaluated, the outer-loop multi-objective optimization is performed with TSEMO, as in Section~\ref{sec:outer_loop_chapter4}.

\subsection{CCD Results and Discussion}\label{sec:flexstage_sim}

\begin{figure}
\centering
\subfloat{
\includegraphics[trim={0mm 0mm 0mm 0mm},clip,width =1\columnwidth, keepaspectratio=true]{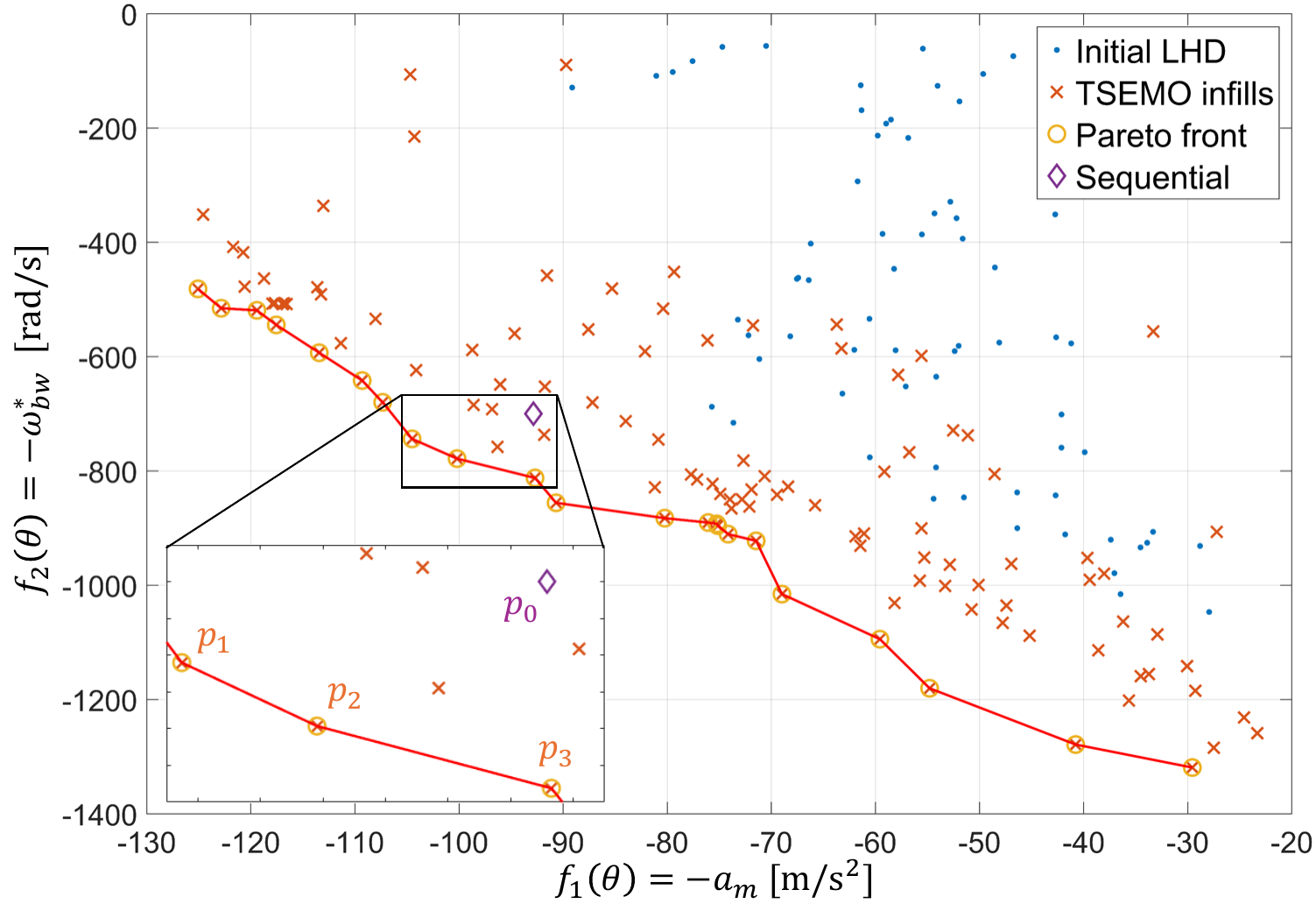}}
\vspace{-2mm}
\caption{TSEMO optimization history and Pareto front for scenario 2. $p_0$: sequentially designed baseline; $p_1$--$p_3$: Pareto-optimal designs that dominate the baseline.}
\label{fig:pareto_front_n_7}
\end{figure}

To evaluate the effectiveness and computational efficiency of the proposed nested CCD framework, we first examine the TSEMO solving process and the obtained Pareto front for scenario 2, shown in Fig.~\ref{fig:pareto_front_n_7}. Here, the blue dots represent the 76 initial LHD sample points, the orange crosses the infill points generated by TSEMO, and the yellow circles the final Pareto front at termination. The initial LHD covers the design space well, giving TSEMO a good starting point from which it progressively approaches the global Pareto front. 
These results show that the surrogate-assisted multi-objective optimization framework can efficiently identify (near) globally optimal designs with reduced computation.

\begin{table}[t!] 
\centering
\renewcommand{\arraystretch}{1.0}
\caption{Performance comparison for scenario 2.}
\label{table:scenario_2}
\vspace{-4mm}
    \begin{center} \begin{small}
        \begin{tabular}{  P{1.2cm}  P{1.4cm} P{1.2cm}  P{1.4 cm} P{1.2 cm}}
        \hline
           &  $a_m~\mathrm{[m/s^2]}$ &  & $\omega_{bw}^*~\mathrm{[rad/s]}$  & \\ \hline
           {$p_0$} & {92.85}&  & {700} & \\
           {$p_1$} & {104}  & {12 \%  $\uparrow$} & {744} & {6\% $\uparrow$} \\
          {$p_2$}  & {100}  & {7.7 \%  $\uparrow$} & {778} & {11 \%  $\uparrow$} \\
          {$p_3$}  & {92.7}  & {$\approx$} & {812} & {16 \%  $\uparrow$} \\
        \hline
        \end{tabular}
            \vspace{-4mm}
    \end{small} \end{center}
\end{table}

\begin{figure}
\centering
\subfloat{
\includegraphics[trim={0mm 0mm 0mm 0mm},clip,width =0.85\columnwidth, keepaspectratio=true]{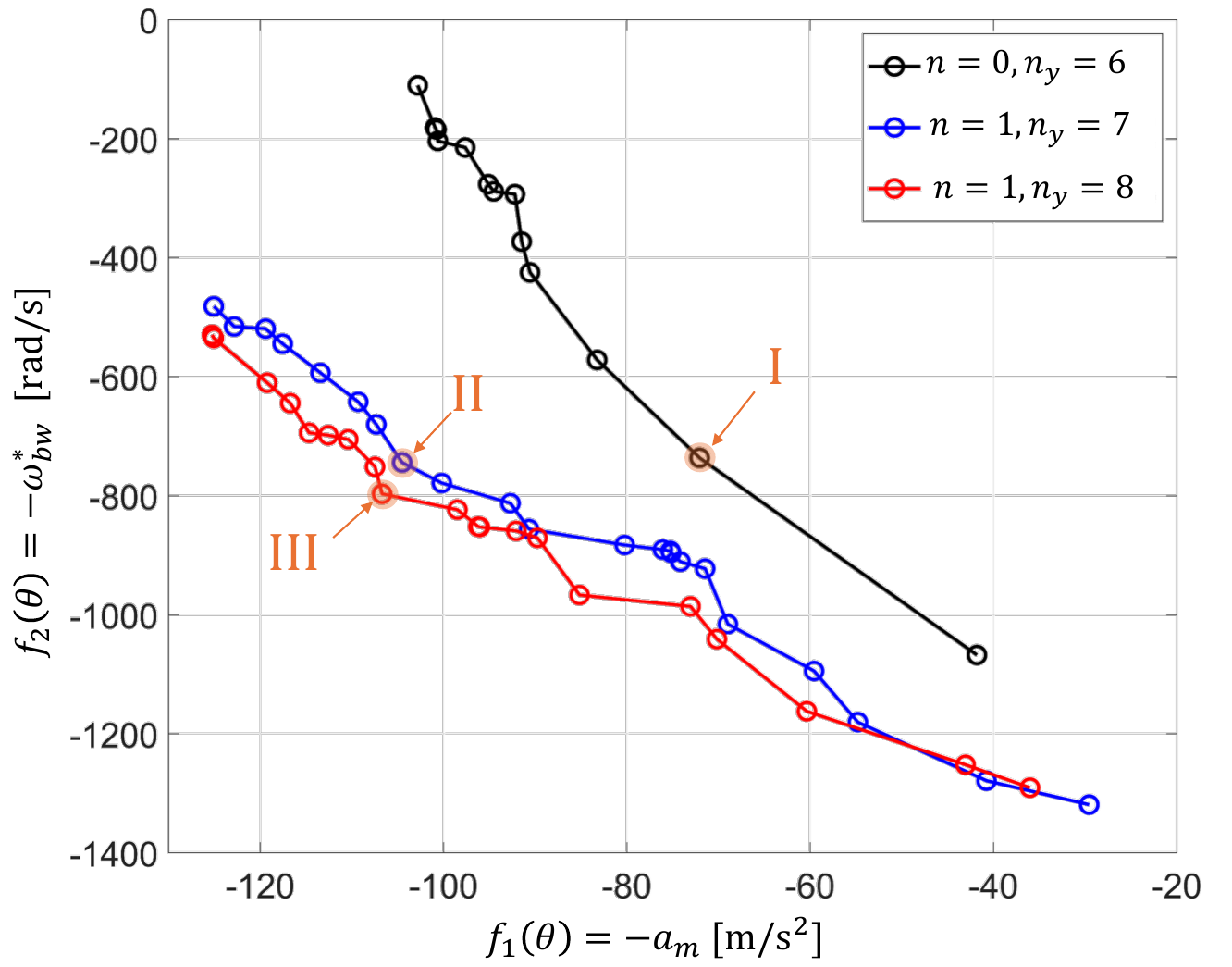}}
\vspace{-2mm}
\caption{Pareto fronts obtained by the nested multi-objective CCD framework for the three scenarios. Points I, II, and III are the designs evaluated in Fig.~\ref{fig:individual_evaluations}.}
\vspace{-4mm}
\label{fig:pareto_fronts}
\end{figure}

To benchmark the resulting designs, the sequentially designed baseline FleXstage (Fig.~\ref{fig:stage_photo}, performance presented in \cite{wu2023transcending}) is marked in Fig.~\ref{fig:pareto_front_n_7} by the purple diamond $p_0$. It can be observed that there are three design points $p_{1,2,3}$ on the Pareto front that dominate the sequentially designed baseline. The performance of the baseline design $\theta_0$ and that of the three designs $p_{1,2,3}$ are summarized in Table~\ref{table:scenario_2}. Designs $p_1$ and $p_2$ achieve both higher acceleration and higher achievable control bandwidth, while $p_3$ achieves a 16\% higher bandwidth at similar acceleration, relative to an already optimized baseline. These results confirm that the proposed nested CCD framework produces designs that outperform the sequentially optimized design by exploiting the synergy between hardware and controller design. 


\begin{figure*}
\centering
\subfloat{
\includegraphics[trim={0mm 0mm 0mm 0mm},clip,width =1.9\columnwidth, keepaspectratio=true]{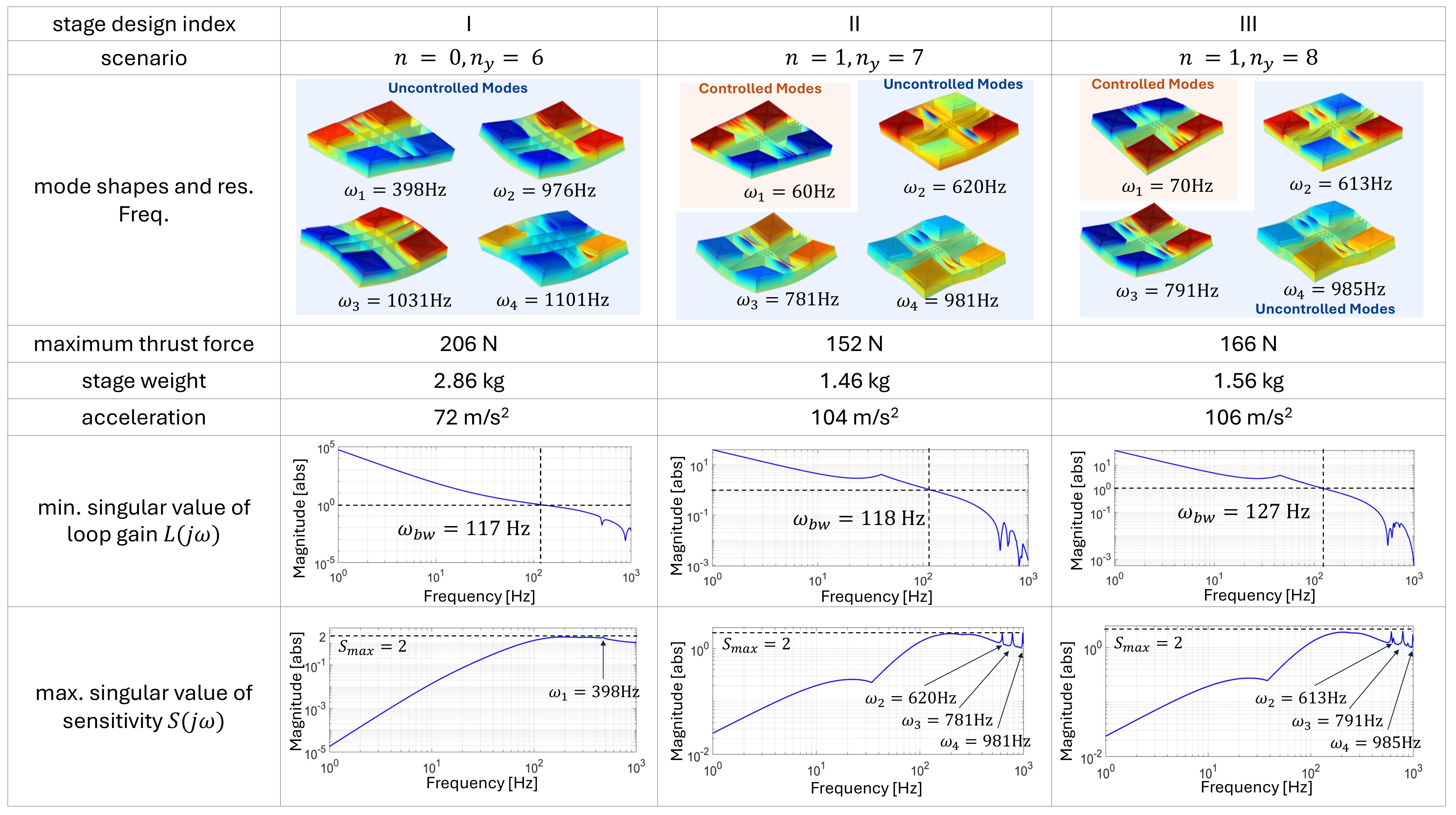}}
\vspace{-2mm}
\caption{Detailed evaluation of designs I, II, and III selected from the Pareto fronts of scenarios 1, 2, and 3, respectively.}
\vspace{-6mm}
\label{fig:individual_evaluations}
\end{figure*} 

To evaluate the framework under different over-actuation and over-sensing configurations, the stage is optimized for each of the three scenarios defined in Section~\ref{sec:flexstage_CCD} (sensor configurations in Fig.~\ref{fig:sensor_placement}). Each scenario uses $76$ initial DOE evaluations followed by $108$ infill evaluations. On average, the inner-loop multi-start optimization takes approximately $20$ minutes without parallel computing, and the structural and EM FE simulations for each outer-loop evaluation take approximately $40$ minutes in total, i.e., about one hour per evaluation.

Fig.~\ref{fig:pareto_fronts} shows the final Pareto fronts for the three scenarios. 
Compared with scenario 1, in which only the rigid-body motion is actively controlled, actively controlling a flexible mode in scenario 2 substantially extends the Pareto front beyond the limits of conventional designs;
Comparing scenarios 2 and 3 shows that, when a flexible mode is actively controlled, adding sensors without increasing the number of controlled modes further improves overall performance;
These results in Fig.~\ref{fig:pareto_fronts} demonstrates that the proposed CCD framework effectively identifies Pareto fronts that fully exploit the benefits of additional sensors while providing design flexibility using a relatively small number of evaluations and a reasonable computational budget.

To examine the resulting system performance in more detail, one design is selected from the Pareto front of each scenario, marked as points I, II, and III in Fig.~\ref{fig:pareto_fronts}. Their EM forces, moving mass, acceleration capability, resonance frequencies and mode shapes, optimized MIMO loop gains, and closed-loop sensitivity functions are shown in Fig.~\ref{fig:individual_evaluations}. 
The loop gains and sensitivity functions show that the control bandwidth of all three designs is effectively maximized while the robustness constraint is strictly satisfied, demonstrating the effectiveness of the inner-loop robust bandwidth optimal control algorithm.

Design I (first column) has a first resonance frequency of $398~\mathrm{Hz}$, well above its control bandwidth of $117~\mathrm{Hz}$. 
With six displacement sensors and no actively controlled flexible mode, its first resonance must be high enough not to limit the control bandwidth, which results in a relatively heavy stage of $2.86~\mathrm{kg}$. 
Nevertheless, the ratio of first resonance frequency to bandwidth is only about 3.4, compared with the common rule of thumb of 5, showing that the proposed CCD framework reduces conservatism by co-optimizing the hardware design, sensor placement, and controller.

Designs II and III (second and third columns of Fig.~\ref{fig:individual_evaluations}) have one actively controlled flexible mode ($n = 1$), so their first mode can be regulated by active control to provide ``servo stiffness''. Indeed, the first (torsional) mode of both stages lies below the control bandwidth, showing that the nested CCD framework automatically introduces the ``selected compliance'' into the stage structure proposed in \cite{wu2025transcending}. Both designs achieve higher acceleration and control bandwidth than design I. These results confirm that the framework introduces structural compliance where beneficial without explicitly enforcing resonance frequency constraints, thereby avoiding the conservatism of sequential approaches.

\begin{figure}
\centering
\subfloat{
\includegraphics[trim={0mm 0mm 0mm 0mm},clip,width =1\columnwidth, keepaspectratio=true]{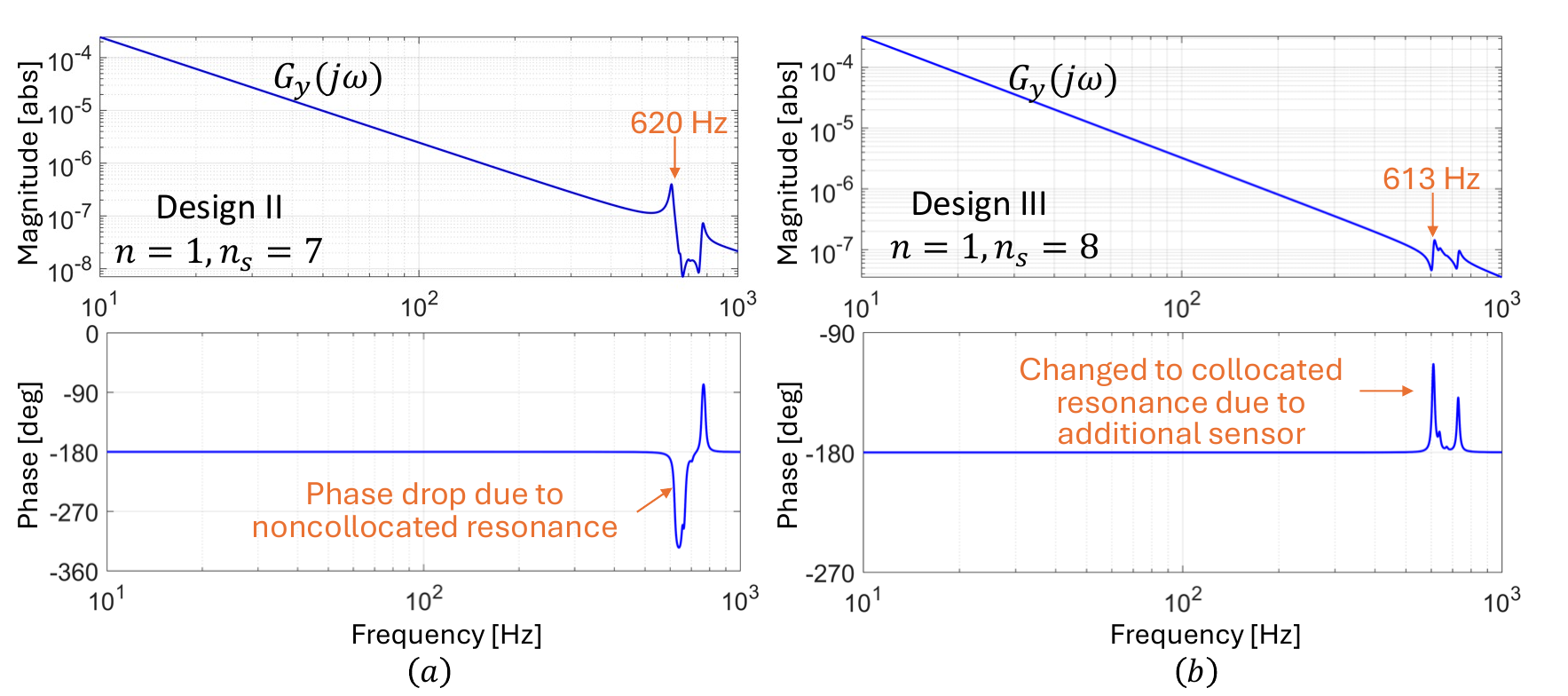}}
\vspace{-2mm}
\caption{Decoupled $y$-axis plant frequency responses. (a) Design II (scenario 2). (b) Design III (scenario 3).}
\vspace{-6mm}
\label{fig:y_axis_comparison}
\end{figure}

Scenarios 2 and 3 differ only in the number of displacement sensors (seven versus eight), and the additional sensor improves the Pareto front in Fig.~\ref{fig:pareto_fronts}. For example, design III achieves a 2\% higher acceleration and a 10\% higher bandwidth than design II (Fig.~\ref{fig:individual_evaluations}). 
To explain this improvement, Fig.~\ref{fig:y_axis_comparison} compares the decoupled $y$-axis plant frequency responses of  design II and  design III. Data show that the additional sensor in the $y$-axis sensor in scenario 3 turns the non-collocated resonance in Fig.~\ref{fig:y_axis_comparison}a into a collocated one, increasing the phase around the resonance frequency and allowing a higher control bandwidth. In addition, the optimized placement of the two $y$-axis sensors reduces the resonance peak magnitude in design III, further enhancing control performance. This shows that additional sensors provide more design freedom to reduce the coupling of flexible modes, consistent with the ``sensor averaging'' design method in \cite{weng2002vibration}.

\vspace{-2mm}
\section{Conclusions and Future Work} \label{sec:conclusion}

In this paper, we proposed a surrogate-assisted nested control co-design framework for lightweight precision motion systems that simultaneously achieves high acceleration and high control bandwidth. By explicitly accounting for the coupling between the multiphysical hardware design and the control design, the framework enables system performance beyond that of sequential design. 
The framework was first validated on a cantilever beam case study, where it closely approximated the reference Pareto front with 90\% fewer function evaluations than a grid search, and where the experimentally measured control bandwidth of the selected design (152~Hz) closely matched the predicted value (154~Hz). The framework was then applied to a magnetically levitated planar precision stage under three scenarios with different numbers of sensors and actively controlled flexible modes. The simulation results show that, owing to its nested structure and surrogate modeling, the framework efficiently identifies (near) globally optimal Pareto fronts with a relatively small number of expensive evaluations. By exploiting hardware-control design synergy, the resulting Pareto-optimal designs dominate a sequentially optimized baseline, improving acceleration by up to 12\% and control bandwidth by up to 16\%. The results further show that over-actuation and additional sensors significantly improve performance, and that the framework fully leverages these benefits while preserving design flexibility. Finally, the framework automatically introduces ``servo stiffness'' and ``selected compliance'' into the optimal designs, generalizing prior heuristic approaches and reducing the conservatism of sequential design methods.

Future work will investigate (a) incorporating design considerations in the thermal domain, (b) expanding the design framework from component level to full system level considering  dynamic error budgeting, and (c) applying the nested CCD framework to a broader range of precision mechatronic systems in which high acceleration and control bandwidth are critical.






\bibliographystyle{elsarticle-num}

\bibliography{ref_bib}

\vspace{-4mm}
\section*{Appendix}

Define that the inner loop parameters are  $\theta_i = [\theta_s^\top, \theta_c^\top]^\top$ and the outer loop ones are $\theta_o$. A simultaneous CCD formulation for a precision motion system can be written in a general form as 
\begin{equation}  \label{eqn:sim_opt_form_abstract}
    \begin{aligned}
        \min_{\theta_o,\theta_i} \quad &f_1(\theta_o)=-a_m,~f_2(\theta_o,\theta_i)=-\omega_{bw}, \\
        \text{s.t.} \quad  & g_1(\theta_o)\leq0, \\
                                            & g_2(\theta_o,\theta_i)\leq 0,
    \end{aligned}
\end{equation}
where $g_1$ refers to the box constraints on $\theta_o$ and $g_2$ represents the robustness constraint depending on both $\theta_i$ and $\theta_o$. Note that acceleration objective $f_1$ depends only on the outer-loop parameter, while the control bandwidth objective depends on both $\theta_o$ and $\theta_i$. 

Let $(\varepsilon_1,\varepsilon_2)$ be a point on the Pareto front of \eqref{eqn:sim_opt_form_abstract}. By $\varepsilon$-constraint method for multi-objective optimization \cite{emmerich2018tutorial}, $\varepsilon_2$ is the optimal value of the following constrained single-objective optimization program
\begin{equation}  \label{eqn:sim_opt_form_abstract_2}
    \begin{aligned}
        \varepsilon_2 = \min_{\theta_o,\theta_i} \quad &f_2(\theta_o,\theta_i)=-\omega_{bw}, \\
        \text{s.t.} \quad    & f_1(\theta_o) \leq \varepsilon_1, \\
                                            & g_1(\theta_o)\leq0, \\
                                            & g_2(\theta_o,\theta_i)\leq 0,
    \end{aligned}
\end{equation}
Following \cite{herber2019nested}, the above simultaneous problem \eqref{eqn:sim_opt_form_abstract_2} is mathematically equivalent to its nested formulation under the condition that a solution exists for the inner-loop problem for every considered $\theta_o$:
\begin{equation}  \label{eqn:nested_opt_form_abstract}
    \begin{aligned}
       \varepsilon_2= \min_{\theta_o,\theta_i} \quad &f_2^*(\theta_o,\theta_i^*)=-\omega^*_{bw}, \\
        \text{s.t.} \quad  & f_1(\theta_o) \leq \varepsilon_1, \\
                                            & g_1(\theta_o)\leq0, \\
                         \theta_i^* = \argmin_{\theta_i}~&f_2(\theta_o,\theta_i), ~ \text{s.t.}~~ g_2(\theta_o,\theta_i)\leq 0.
    \end{aligned}
\end{equation}

By applying the $\varepsilon$-constraint method again, we conclude that $(\varepsilon_1,\varepsilon_2)$ is also a Pareto solution to the following nested multiobjective CCD formulation
\begin{equation}  \label{eqn:nested_opt_form_abstract}
    \begin{aligned}
        \min_{\theta_o,\theta_i} \quad &f_1(\theta_o)=-a_m,~f_2^*(\theta_o,\theta_i^*)=-\omega^*_{bw}, \\
        \text{s.t.} \quad    & g_1(\theta_o)\leq0, \\
                         \theta_i^* = \argmin_{\theta_i}~&f_2(\theta_o,\theta_i), ~ \text{s.t.}~~ g_2(\theta_o,\theta_i)\leq 0.
    \end{aligned}
\end{equation}
Note that \eqref{eqn:nested_opt_form_abstract} is a general form of nested CCD program \eqref{eqn:outer_loop}. Apply the equivalence above to all points on the Pareto front of the simultaneous program, we conclude that the entire Pareto front of simultaneous and nested formulations are mathematically equivalent.

\end{document}